\documentclass[%
 reprint,
 amsmath,amssymb,
 aps,
]{revtex4-2}

\usepackage{graphicx}
\usepackage{dcolumn}
\usepackage{bm}
\usepackage[mathscr]{eucal}

\begin{document}

\preprint{}

\title{SuperMS: Supercell mode-space method for efficient, real-space-equivalent quantum transport simulation of complex three-dimensional systems}

\author{Mincheol Shin}
 \email{mshin@kaist.ac.kr}
\affiliation{%
School of Electrical Engineering,
Korea Advanced Institute of Science and Technology, Daejeon 34141, Rep. of Korea
}

\date{\today}
\begin{abstract}
In this work, we introduce the supercell mode-space (SuperMS) method as a novel approach for quantum transport simulations of nanoscale semiconductor devices using the non-equilibrium Green’s function formalism. SuperMS offers the accuracy and versatility of the real-space method while achieving orders-of-magnitude gains in computational efficiency. Although SuperMS inherits its name from the mode-space (MS) method, it is fundamentally distinct from conventional MS. Whereas conventional MS builds the global device representation from local modes of a periodic unit cell, SuperMS constructs local modes from the global physical states of the entire device. This fundamental distinction gives rise to the intrinsic flexibility and automatic adaptability of SuperMS, allowing arbitrary partitioning of the simulation domain while ensuring a minimal number of modes in each partition. Devices with complex geometries and current paths, which have generally necessitated real-space formulations, can now be simulated with the computational efficiency of the MS method, as can problems with rapidly varying potential profiles. By eliminating all the intrinsic limitations of conventional MS, SuperMS breaks the computational barrier to large-scale quantum transport simulations. We demonstrate its capabilities through computationally demanding problems, such as the calculation of gate leakage currents in gate-all-around nanowire transistors and full quantum transport simulations of five-stack nanosheet field-effect transistors with top contacts.

\end{abstract}

\maketitle

\section{\label{sec_introduction}Introduction}

The non-equilibrium Green’s function (NEGF) approach has become the state-of-the-art approach for quantum mechanical transport simulations of nanoscale semiconductor devices~\cite{Lake1997,Anantram2008}. Its role is becoming increasingly critical as device technology advances toward complex three-dimensional (3D) architectures and devices based on novel materials. In particular, next-generation devices such as nanosheet field-effect transistors (NSFETs)~\cite{Loubet2017,Bae2018} demand simulation domains that encompass wide epitaxial source/drain regions and require rigorous treatment of complex current paths arising from intricate 3D geometries~\cite{KimKyoungYeon2025,ParkHH2018}. Furthermore, the growing importance of oxide semiconductor channels, which exhibit strong structural and compositional disorder, makes large-scale statistical simulations indispensable~\cite{Belmonte2020,ShinIEDM2024}.

For these emerging advanced devices, NEGF should serve both as an essential predictive modeling framework and as a calibration reference for industry-standard drift-diffusion-based TCAD tools. However, the application of NEGF to realistic 3D devices remains computationally challenging because systems with complex geometries and current paths require real-space formulations. Given the $O(N^3)$ scaling of the computational complexity, simulations of devices with characteristic dimensions of several tens of nanometers become prohibitively expensive in terms of computation time and memory requirements.

The mode-space (MS) method has been widely used to reduce computational cost~\cite{Venugopal2002,Wang2004,Luisier2006,Afzalian2009,Shin2016}. While effective for systems with homogeneous channels and uniform cross-sections, the conventional MS approach relies on the identification of a periodic unit cell and therefore suffers from severe limitations when applied to devices with heterogeneous geometries, rapidly varying potentials, or complex current paths. As a result, NEGF simulations have largely been limited to small or idealized structures, leaving a gap between existing methodological capability and the requirements of realistic device modeling.

In this work, we present the supercell mode-space (SuperMS) method, a fundamentally new method for overcoming the computational barrier to NEGF simulations of realistic devices. Although SuperMS inherits its name from the MS method, it is not an extension of the conventional MS method by any means. Rather, it is fundamentally distinct from conventional MS and can be regarded as a model equivalent to the real-space method. Whereas conventional MS constructs a device representation from local modes derived from a periodic unit cell, SuperMS proceeds in the opposite direction: it derives local bases from the global Bloch states of the entire device. It is this reversal from local-to-global to global-to-local basis construction, rather than merely the extension of a unit cell to a supercell, that gives rise to the intrinsic flexibility and automatic adaptability of SuperMS. These properties enable SuperMS to combine the accuracy and versatility of the real-space method with the computational efficiency of the MS method.

SuperMS has its origin in the recently proposed MS method for heterostructures, in which density functional theory Hamiltonians were employed for atomistic NEGF simulations of various heterostructures~\cite{Shin2021}. In dealing with heterostructures, there emerged the need to develop an MS method that does not rely on the periodicity of unit cells, since constituent cells of a heterostructure are not meant to be repeated periodically. The solution was to use the supercell Bloch states and construct a transformation matrix in block-diagonal form. More recently, we identified the salient features of this method when combined with the effective-mass Hamiltonian, coined the name SuperMS, and demonstrated its real-space accuracy~\cite{ShinIEDM2025}.

In the present work, we substantially advance beyond the previous report by establishing the mathematical foundation of SuperMS, elucidating its intrinsic properties, presenting a novel Green’s function method tailored to SuperMS, and incorporating phonon scattering. We demonstrate the versatility of SuperMS through simulations involving stacked nanosheet geometries, rapidly varying potentials, complex current paths imposed by top contacts, and multiterminal configurations for gate leakage calculations.

\section{\label{sec_method}SuperMS Method}

The term SuperMS reflects the use of a supercell in place of a conventional unit cell. However, the defining feature of SuperMS is not the use of a supercell itself, but the construction of local bases from its global Bloch states. This distinction underlies the unique properties of SuperMS, as will be elaborated in subsequent sections. In Ref.~\cite{Shin2021}, an MS approach based on supercells was developed in the context of heterostructure simulations, focusing on atomistic Hamiltonians such as TB and DFT Hamiltonians. SuperMS as presented in this work is essentially the same as the heterostructure MS method developed for atomistic simulations, but there are two important differences as the effective-mass Hamiltonian is employed in this work. First, the entire device is treated as a supercell. Second, the issue of unphysical states that may arise with atomistic Hamiltonians is absent. These properties also apply to the k$\cdot$p Hamiltonian. In what follows, we describe the SuperMS procedure in detail, focusing on the effective-mass Hamiltonian.

\subsection{Construction of the SuperMS basis}

\begin{figure}[tb]
\includegraphics[width=\columnwidth]{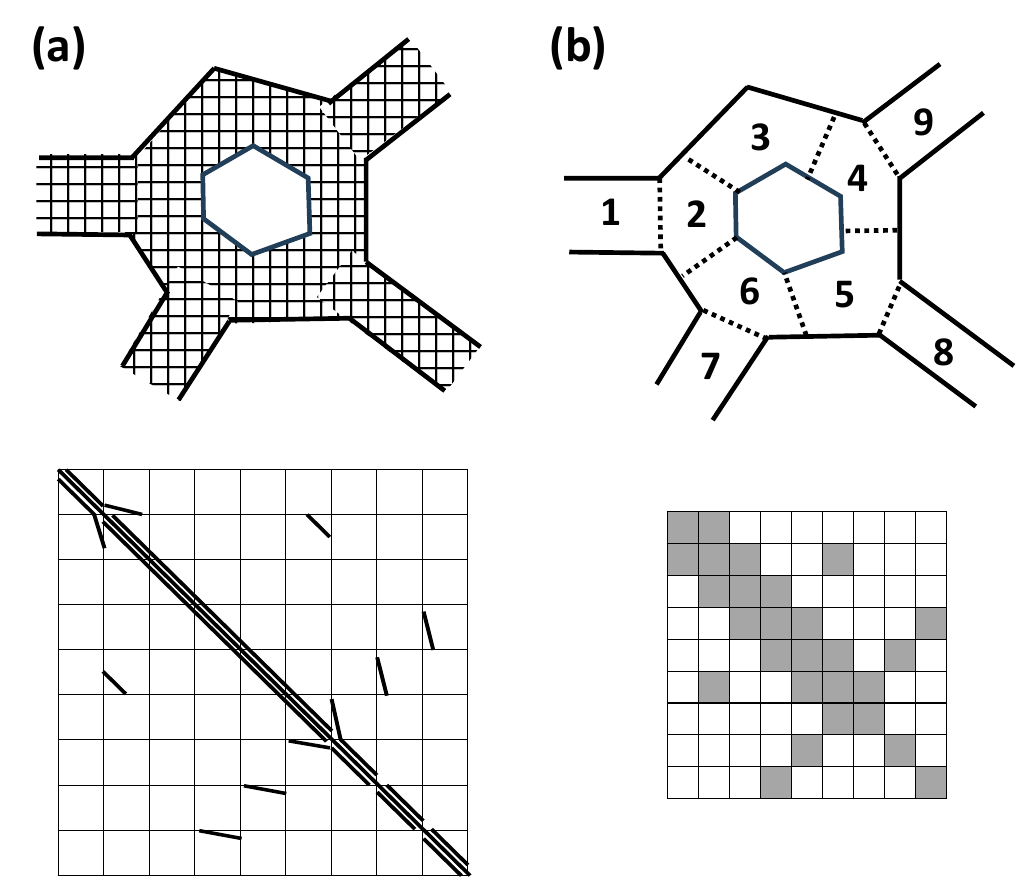}
\caption{\label{fig_partition}(a) Real-space grid of an arbitrarily shaped structure and its schematic Hamiltonian matrix pattern. (b) An example of SuperMS partitioning and the corresponding Hamiltonian matrix pattern. The real-space Hamiltonian is sparse, with nonzero elements represented by thick lines, whereas the SuperMS Hamiltonian is block-sparse, with its nonzero blocks being dense and shaded in gray.}
\end{figure}

Given a device structure of arbitrary geometry, we first perform a real-space discretization to construct the Hamiltonian of the entire structure. For the effective-mass Hamiltonian of the form
\begin{equation}
    H = -{\hbar^2 \over 2} \left( {1\over m_x} {\partial^2 \over \partial x^2}+{1\over m_y}{\partial^2 \over \partial y^2}+{1\over m_z}{\partial^2 \over \partial z^2} \right) + V(x,y,z),
\end{equation}
we employ a simple seven-point finite difference stencil, with the discretization in the $x$ direction given by
\begin{equation}
    {\partial^2 \over \partial x^2}\Psi \rightarrow {{\Psi_{i+1,j,k}+\Psi_{i-1,j,k}-2\Psi_{i,j,k}} \over {\Delta x}^2 },
\end{equation}
and similarly for the $y$ and $z$ directions. Figure~\ref{fig_partition}(a) shows the real-space grid of an arbitrarily shaped device structure and the resulting Hamiltonian matrix pattern.

We then partition the device structure into $P$ partitions. An important feature of SuperMS is that the partitioning can be arbitrary, as illustrated in Fig.~\ref{fig_partition}(b). The real-space Hamiltonian is then written in block matrix form as
\begin{equation}
    \mathscr{H}=\left[
    \begin{array}{ccccc}
         H_{11}& H_{12} &  ... &H_{1P}  \\
         H_{21} & H_{22} & ... & H_{2P} \\
         ... & ... &  ... & ... \\  
        H_{P1} & H_{P2} &  ... & H_{PP}
    \end{array}
    \right],
    \label{eq_SuperH}
\end{equation}
where $H_{bb'}$ is a block Hamiltonian matrix of size $N_b\times N_{b'}$, and $N_b$ is the dimension of the real-space Hamiltonian for partition $b$ ($1\leq b\leq P$).

The goal of SuperMS is to construct a block-diagonal transformation matrix $\mathscr{U}$ of the form
\begin{equation}
    \mathscr{U}=\left[
        \begin{array}{ccccc}
        U_1&0&...&0\\
        0&U_2&...&0\\
        ...&...&...&0\\
        0&0&0&U_P
        \end{array}
    \right]
    \label{eq_U}
\end{equation}
where each block-diagonal element $U_b$ has dimensions $N_b \times n_b$, with $n_b$ denoting the number of modes in partition $b$ and $n_b \ll N_b$. Through this transformation, we obtain a reduced-size MS Hamiltonian,
\begin{equation}
    h=\mathscr{U}^\dagger \mathscr{H} \mathscr{U}=\left[
    \begin{array}{ccccc}
         h_{11} & h_{12} &  ... & h_{1P}  \\
         h_{21} & h_{22} &  ... & h_{2P} \\
         ... & ... & ... &  ... \\  
         h_{P1} & h_{P2} &  ... & h_{PP}
    \end{array}
    \right]
    \label{eq_h}
\end{equation}
where
\begin{equation}
    h_{bb'}=U_b^\dagger H_{bb'} U_{b'}.
    \label{eq_hbb}
\end{equation}

\begin{figure}[tb]
\includegraphics[width=0.75\columnwidth]{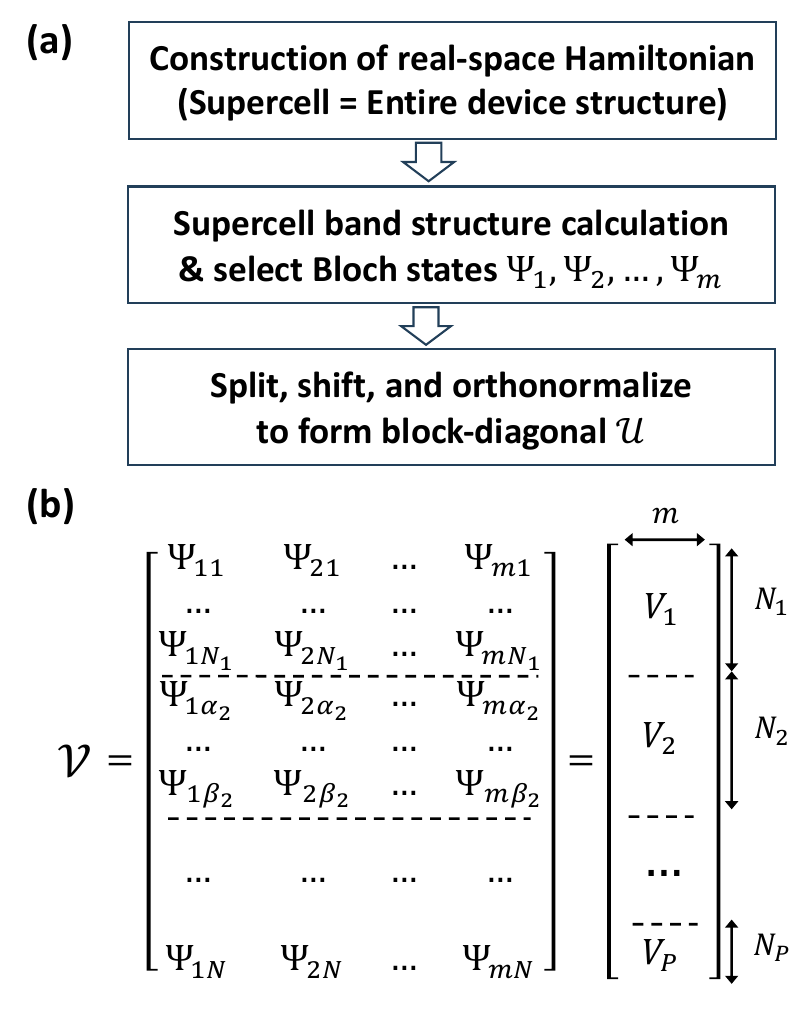}
\caption{\label{fig_SuperMS}(a) Overall SuperMS procedure. (b) Illustration of the splitting step, where $\alpha_2 = N_1 +1$, $\beta_2 = N_1 + N_2$, and $N=\sum_{b=1}^P N_b$. $N_b$ is the number of real-space grid points or, equivalently, the dimension of the real-space Hamiltonian in partition $b$.}
\end{figure}

We now describe how to construct the block-diagonal transformation matrix $\mathscr{U}$. The overall procedure is outlined in Fig.~\ref{fig_SuperMS}(a). Firstly, we calculate the real-space band structure of the supercell, which comprises the entire device under consideration. For a nanowire structure, for instance, the supercell band structure is obtained by solving the eigenvalue problem
\begin{equation}
    \mathscr{H}_k \Psi_{\mu k} = E_{\mu k} \Psi_{\mu k}
    \label{eq_Ek}
\end{equation}
with
\begin{equation}
    \mathscr{H}_k = \mathscr{H} +e^{ikd} \mathscr{W}+e^{-ikd} \mathscr{W}^\dagger,
    \label{eq_Hk}
\end{equation}
where $\mathscr{H}$ is the supercell Hamiltonian of Eq.~(\ref{eq_SuperH}), $\mathscr{W}$ is the Hamiltonian matrix that couples the periodically repeated supercells, and $d$ is the length of the supercell. For a nanowire structure with nearest-neighbor interaction and blocks 1 and $P$ located at the leftmost and rightmost ends of the supercell, respectively, only $H_{P,P+1}$ is nonzero in $\mathscr{W}$. It is also possible to set $\mathscr{W}=0$ when the device structure does not naturally lend itself to periodic repetition, as in the case of a three-terminal device. For numerical implementation, we use the FEAST package~\cite{Polizzi2009} as a sparse eigensolver in real space, which is particularly effective for solving large-scale sparse eigenvalue problems within a specified energy window.

The next step is to construct an initial transformation matrix $\mathscr{V}$ using the supercell Bloch states within some preset energy window $E_{win}$, which is typically $0.5 \sim 1\,{\mathrm{eV}}$ from the conduction band bottom $E_{CBM}$. Specifically, we solve Eqs.~(\ref{eq_Ek})-(\ref{eq_Hk}) with $k=0$ for the parabolic effective-mass Hamiltonian, and select a set of Bloch states $\{\Psi_\mu\}$ in the energy range of $E_{CBM} < E < E_{CBM} + E_{win}$, where $\mu = 1,\ldots,m$ and $m$ is the number of selected Bloch states. We then construct a transformation matrix whose columns are the selected Bloch states,
\begin{equation}
    \mathscr{V} = \left[\Psi_1, \Psi_2, ...,\Psi_m\right].
    \label{eq_V0}
\end{equation}

This constitutes the initial basis matrix of the supercell before conversion to block-diagonal form. The matrix $\mathscr{V}$ has dimensions $N\times m$, where $N$ is the dimension of the real-space supercell Hamiltonian or, equivalently, the total number of grid points of the entire structure. These steps are identical to those used to construct the transformation matrix in the conventional single-cell MS method, except that a supercell is used in place of a single unit cell.

With the initial basis matrix $\mathscr{V}$ in Eq.~(\ref{eq_V0}), we perform a sequence of splitting, shifting, and orthonormalization steps as follows. First, we split $\mathscr{V}$ row-wise into $P$ submatrices, $V_1,V_2,V_b,...,V_P$, where $V_b$ has dimensions $N_b\times m$. See Fig.~\ref{fig_SuperMS}(b) for an illustration of the splitting. As noted previously, the partitioning can be arbitrary without any restrictions. Specifically, $V_b$ is expressed as
\begin{equation}
    V_b = \left(\begin{array}{llll}
          \Psi_{1,\alpha _b} & \Psi_{2,\alpha_b} & \cdots & \Psi_{m,\alpha_b} \\
          \cdots & \cdots & \cdots & \cdots \\
          \cdots & \cdots & \cdots & \cdots \\
          \Psi_{1,\beta_b} & \Psi_{2,\beta_b} & \cdots & \Psi_{m,\beta_b} \\
    \end{array}\right),
    \label{eq_Ub}
\end{equation}
where $\alpha_b \equiv \sum_{j}^{b-1}N_{j}+1$ and $\beta_b \equiv \sum_{j}^{b}N_{j}$ are the global indices of the first and last elements of partition $b$, respectively.

We then shift the submatrices $V_b$ to the diagonal positions and orthonormalize them to form a block-diagonal matrix $\mathscr{U}$:
\begin{equation}
    \mathscr{V}=\left(
    \begin{array}{cc}
         V_1  \\
         V_2  \\
         \cdots  \\
         \cdots \\
         V_P
    \end{array}
    \right)
    \Rightarrow
    \mathscr{U}=\left[
        \begin{array}{ccccc}
        U_1&0&0&0&0\\
        0&U_2&0&0&0\\
        0&0&\cdots&0&0\\
        0&0&0&\cdots&0\\
        0&0&0&0&U_P
        \end{array}
    \right].
    \label{eq_U_construct}
\end{equation}
The orthonormalization is done individually: for each $V_b$, the $m$ column vectors are orthonormalized, typically resulting in a reduced set of $n_b$ orthonormal column vectors, with $n_b<m$. The resulting submatrices are $U_b$. For the effective-mass Hamiltonian, the resulting $\mathscr{U}$ serves as the transformation matrix used for the SuperMS transformation in Eqs.\ (\ref{eq_U})-(\ref{eq_hbb}).

\subsection{Mathematical justification}

The mathematical rationale for constructing $\mathscr{U}$ in the block-diagonal form of Eq.~(\ref{eq_U_construct}) follows directly from the relationship between the subspaces spanned by $\mathscr{V}$ and $\mathscr{U}$. The original basis matrix $\mathscr{V}$ is partitioned into $P$ submatrices $V_1,V_2,\ldots,V_P$, as shown on the left side of Eq.~(\ref{eq_U_construct}). Through the splitting and shifting procedure followed by orthonormalization, a local orthonormal basis $U_b$ is constructed for the column space of each $V_b$. Provided that no linearly independent basis directions are discarded, we have
\begin{equation}
    V_b = U_b C_b.
\end{equation}
Consequently,
\begin{equation}
    \mathscr{V} =
    \begin{pmatrix}
        U_1 & 0 & \cdots & 0 \\
        0 & U_2 & \cdots & 0 \\
        \vdots & \vdots & \ddots & \vdots \\
        0 & 0 & \cdots & U_P
    \end{pmatrix}
    \begin{pmatrix}
        C_1 \\
        C_2 \\
        \vdots \\
        C_P
    \end{pmatrix}
    = \mathscr{U}C,
\end{equation}
which directly establishes the subspace inclusion
\begin{equation}
    \operatorname{Range}(\mathscr{V})
    \subseteq
    \operatorname{Range}(\mathscr{U}).
\end{equation}
Since $\mathscr{U}^\dagger\mathscr{U}=I$, it follows that
\begin{equation}
    C = \mathscr{U}^\dagger\mathscr{V},
    \qquad
    \mathscr{U}\mathscr{U}^\dagger\mathscr{V}
    = \mathscr{V}.
\end{equation}
Since $\mathscr{U}\mathscr{U}^\dagger$ is the orthogonal projector onto the SuperMS subspace, the above identity
demonstrates that the originally selected global physical subspace is exactly preserved by construction.

We now consider the Bloch Hamiltonian $\mathscr{H}(k)$ and the corresponding selected Bloch states $\mathscr{V}(k)$ at a wavevector $k$ used in the basis construction. For notational simplicity, we suppress the explicit $k$ dependence in the following derivation. The selected global Bloch states satisfy
\begin{equation}
    \mathscr{H}\mathscr{V} = \mathscr{V}\Lambda,
\end{equation}
where $\Lambda$ is the diagonal matrix of the corresponding eigenvalues. Using $\mathscr{V}=\mathscr{U}C$ and applying the transformation of Eq.~(\ref{eq_h}), we obtain
\begin{eqnarray}
    hC
    &=& \mathscr{U}^\dagger
         \mathscr{H}\mathscr{U}C
    \nonumber \\
    &=& \mathscr{U}^\dagger
         \mathscr{H}\mathscr{V}
    \nonumber \\
    &=& C\Lambda.
\end{eqnarray}
Therefore, the originally selected eigenvalues are exactly retained in the reduced Hamiltonian, and the corresponding global Bloch states are exactly recovered through $\mathscr{V}=\mathscr{U}C$.

Another important property of this construction is the minimum dimensionality of the local bases. Any block-diagonal basis matrix capable of representing all the originally selected global states must contain, within each partition $b$, the column space of $V_b$. Since $U_b$ is an orthonormal basis for precisely this column space, SuperMS attains the minimum possible number of modes in each partition,
\begin{equation}
    n_b = \operatorname{rank}(V_b),
\end{equation}
and hence the minimum total basis dimension,
\begin{equation}
    n_{\min} = \sum_{b=1}^{P}\operatorname{rank}(V_b).
\end{equation}
More precisely, for a given partitioning, SuperMS constructs the unique smallest block-local subspace containing the originally selected global physical subspace.

\begin{figure}[tb]
\includegraphics[width=\columnwidth]{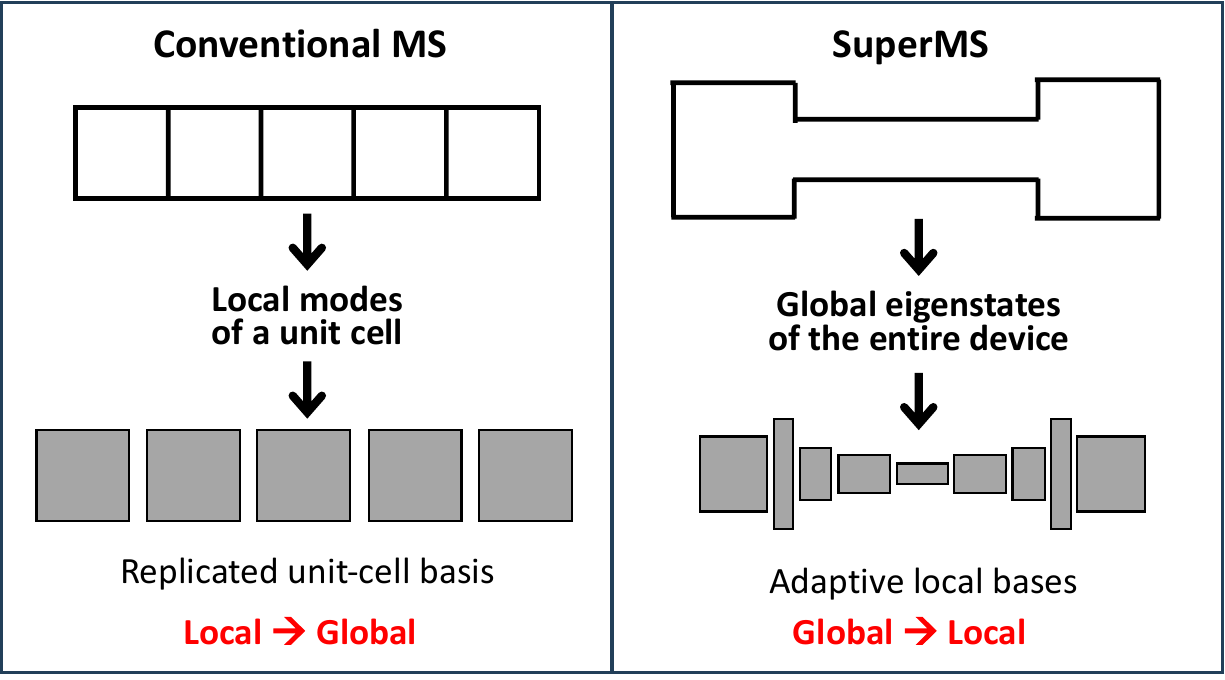}
\caption{\label{fig_SuperMS_concept} Fundamental distinction between conventional MS and SuperMS. Conventional MS constructs the global device representation by replicating a unit-cell basis, whereas SuperMS derives adaptive local bases from the global eigenstates of the entire device.}
\end{figure}

These properties follow solely from the underlying subspace relationships and are independent of the specific form of the Hamiltonian. They therefore hold for both atomistic and non-atomistic Hamiltonians in an orthonormal representation. Unlike the conventional MS method, which constructs local bases from the Bloch states of periodic unit cells, SuperMS derives local bases directly from globally selected physical states. This global-to-local basis construction is the fundamental distinction between the two methods. This conceptual difference between conventional MS and SuperMS is highlighted in Fig.~\ref{fig_SuperMS_concept}.

We note that a low-rank approximation to the NEGF equations based on global eigenstates has previously been developed~\cite{Zeng2013}. Unlike this approach, which employs a projected position operator to construct a reduced real-space representation, SuperMS directly constructs spatially confined local bases for arbitrarily defined partitions, irrespective of the dimensionality and geometry of the device. The contact block reduction (CBR) method~\cite{Mamaluy2003,Ryu2012} also exploits global eigenstates and accommodates arbitrary device geometries. However, whereas CBR confines the required matrix inversion to the contact subspace, SuperMS reduces the dimensionality of the Hamiltonian itself while preserving its spatial block structure. This feature naturally facilitates recursive Green’s function calculations, including those involving inelastic scattering.

\subsection{Implementation considerations}

For both effective-mass and k$\cdot$p Hamiltonians, the steps described above are sufficient to construct SuperMS. The reduced Hamiltonian $h$ in Eq.~(\ref{eq_h}), transformed by $\mathscr{U}$ of Eq.~(\ref{eq_U_construct}), faithfully reproduces the supercell band structure within the target energy window without introducing unphysical states. For atomistic Hamiltonians, however, the above procedure generally introduces unphysical states, requiring elaborate procedures for their removal~\cite{Shin2021}. 

Both singular value decomposition (SVD) and the modified Gram--Schmidt (MGS) method are employed for the orthonormalization and truncation of the local basis vectors. The numerical truncation yields an approximate representation of the originally selected global physical subspace, with the accuracy governed by the truncation criterion. SVD generally provides a more compact basis and is therefore used in most simulations. However, wavefunction components with small amplitudes can be physically important in some cases, particularly in tunneling-dominated transport. In simulations requiring high accuracy for very small currents, such as gate leakage currents, the MGS method is employed, as it has been found empirically to provide higher accuracy.

For transport simulations, examples of which are presented in subsequent sections, the above SuperMS procedure needs to be performed only once at the beginning of the simulation, typically assuming a flat potential profile throughout the device. The resulting transformation matrix can then be reused as the potential profile changes in response to the applied drain or gate voltages. With the reduced Hamiltonian matrices obtained by the SuperMS transformation, the retarded and lesser Green's functions are calculated in mode space, from which the current and charge densities are determined using standard formalisms~\cite{Lake1997,Anantram2008,Shin2016}. Note that computing the charge density requires an inverse transformation back to real space. Similarly, electron-phonon scattering self-energies are calculated in mode space, using form factors for the mode-to-real-space transformation~\cite{Jin2006,Afzalian2011,Carrillo-Nunez2021}.

\section{Salient Features of SuperMS}

\subsection{\label{sec_partiting}Real-space-like Flexible Partitioning}

In NEGF simulations, an advantage of the real-space method is that it can be applied to devices of arbitrary geometry. In contrast, the conventional MS method is largely restricted to devices with uniform cross-sections for which layer-by-layer discretization is possible. The real-space approach is thus indispensable for treating structures with complex geometries and current paths. For instance, multi-gate terminal structures (see Fig.~\ref{fig_GL_device} of Section \ref{sec_gateleakage}) and NSFET structures (see Fig.~\ref{fig_nsfet_device} of Section \ref{sec_nanosheetFET}) render the conventional MS method highly inefficient, requiring the use of the real-space method instead~\cite{LuisierIEDM2007,KimKyoungYeon2025}. The real-space Hamiltonian matrix patterns shown in Fig.~\ref{fig_partition}(a) and Fig.~\ref{fig_nsfet_partition}(c) of Section~\ref{sec_nanosheetFET} illustrate this point. 

Instead of the layer-by-layer partitioning required by the conventional MS method, it would be desirable to naturally partition the device based on the geometry of the structure, as shown in Fig.~\ref{fig_partition}(b), and reduce the Hamiltonian size of each partition with a minimal number of modes. SuperMS accomplishes precisely this. In other words, much like the real-space method, SuperMS can be applied to devices of arbitrary geometry, with complete flexibility in partitioning. This flexibility is a key feature that enables SuperMS to achieve the versatility of the real-space method.

\begin{figure}[tb]
\includegraphics[width=\columnwidth]{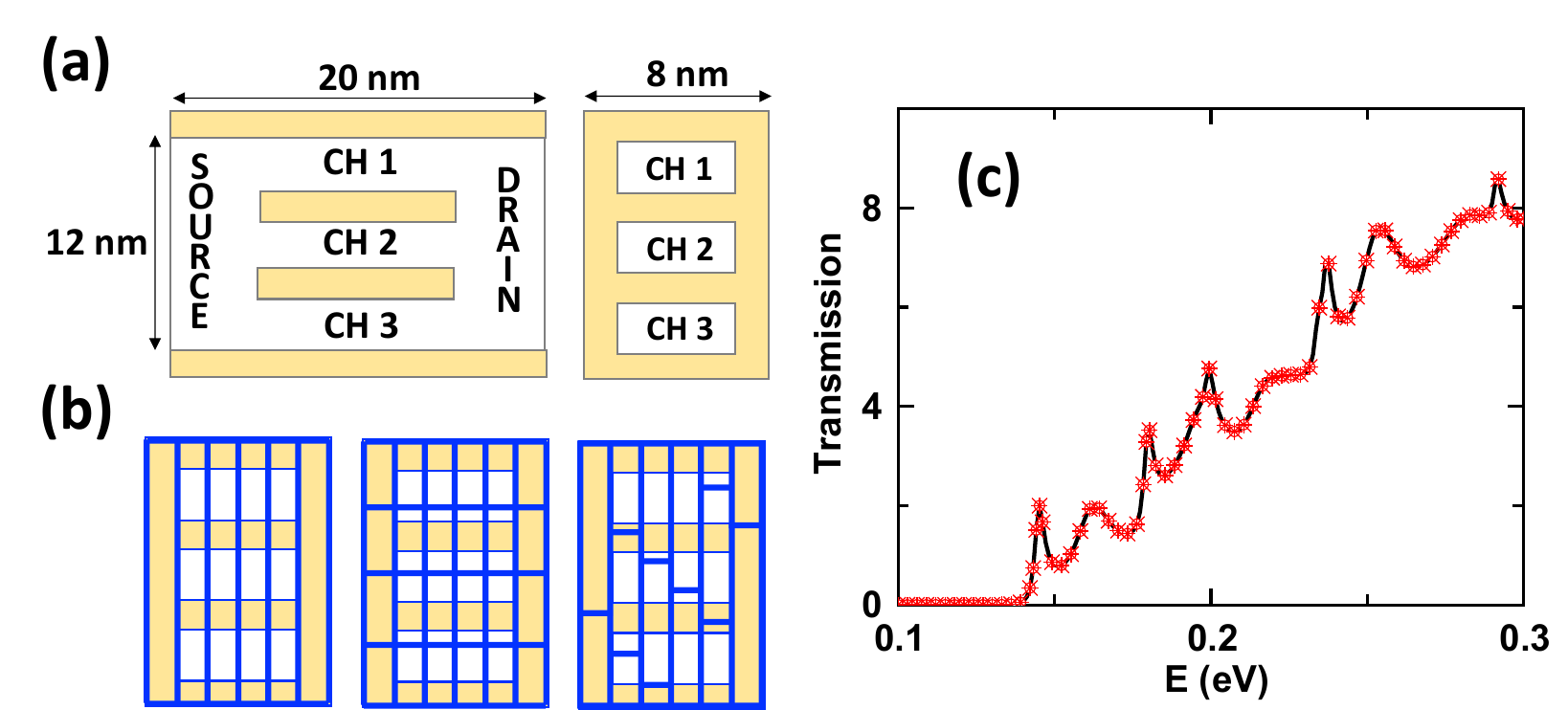}
\caption{\label{fig_various_partition}(a) Three-channel NSFET structure: side view (left) and cross-sectional view (right). (b) Three different partitioning schemes applied to the same structure, shown in the cross-sectional view. (c) Calculated transmission. The solid black line represents the real-space result, whereas the symbols in red denote the SuperMS results. Crosses, pluses, and circles correspond to the partitioning schemes in (b) from left to right. The SuperMS results obtained using the three partitioning schemes overlap with one another.}
\end{figure}

As an example, Fig.~\ref{fig_various_partition} shows a three-dimensional NSFET structure with three nanosheets connecting the source and drain regions. Three different partitioning schemes are applied to the structure, and transmission is calculated for each scheme. As shown in the figure, the SuperMS results are in excellent agreement with the real-space transmission, and all three partitioning schemes yield nearly identical results~\cite{ShinIEDM2025}.

As will be demonstrated in the following subsections, SuperMS ensures a minimal number of modes in each of the partitions. Only a few extra modes are automatically added to account for variations in geometry, potential, or other physical parameters. Although we employ the finite difference method in this work, SuperMS is independent of the particular discretization scheme. In particular, the finite element method can also be employed without requiring any additional treatment.

\subsection{\label{sec_salient features}Automatic adaptability}

\subsubsection{\label{subsec_adapt_geometry}Adaptability to spatially varying geometry}

\begin{figure}[tb]
\includegraphics[width=\columnwidth]{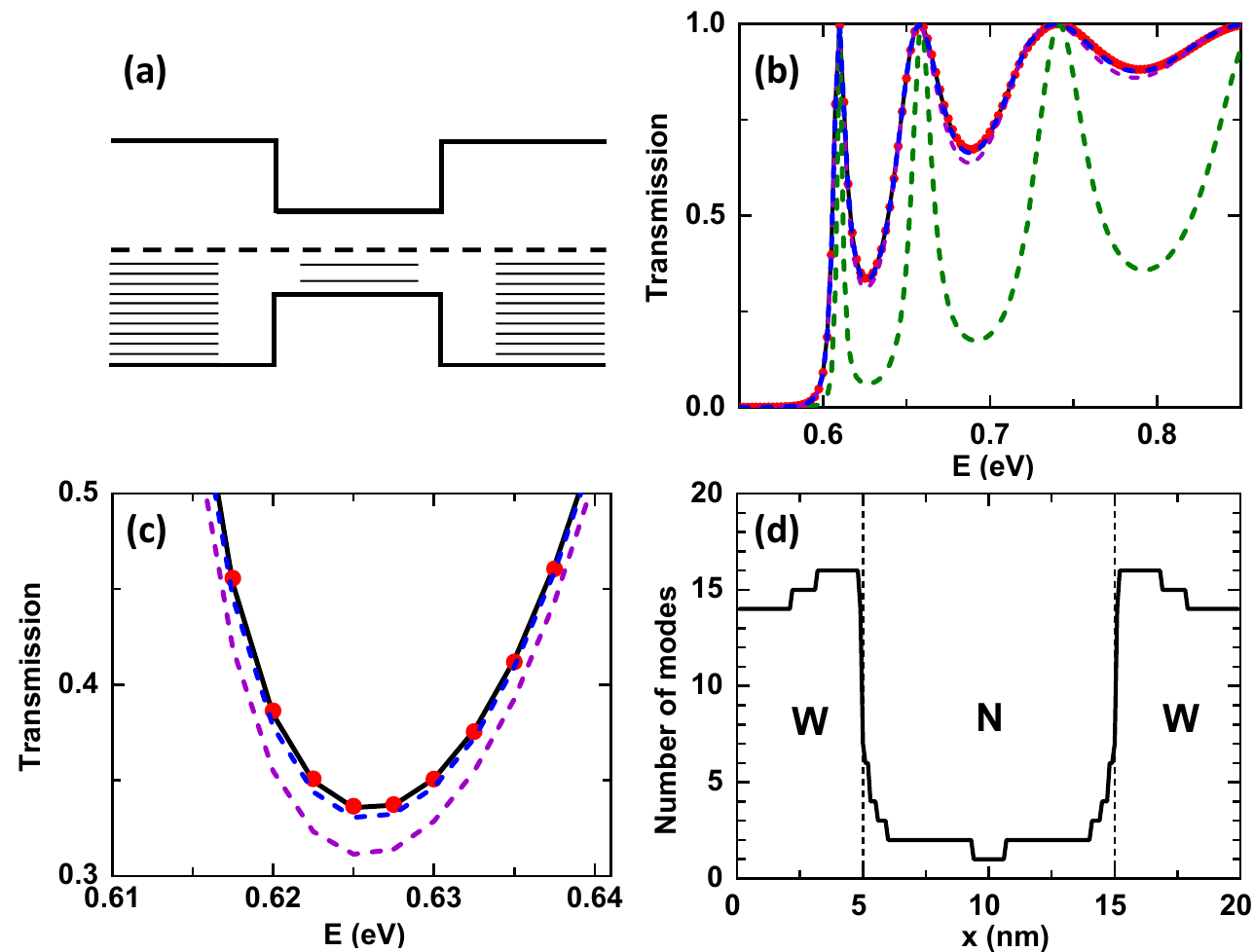}
\caption{\label{fig_WNW}(a) Schematic of a wide/narrow/wide nanowire structure. (b) Calculated transmission for the cross-sections of $5\,\mathrm{nm}\times 5\,\mathrm{nm}$ and $2\,\mathrm{nm} \times 2\,\mathrm{nm}$ in the wide and narrow regions, respectively. (c) Magnified view of (b). In (b) and (c), the solid line represents the real-space result, the red dots the SuperMS result, and the dashed lines the conventional MS results. For the conventional MS results, as the energy window $E_{win}$ increases from $0.75\,{\mathrm{eV}}$ (green) $\rightarrow 5\,{\mathrm{eV}}$ (purple) $\rightarrow 10\,{\mathrm{eV}}$ (blue), the corresponding numbers of modes increase from $14 \rightarrow 119 \rightarrow 270$ in the wide region and from $1 \rightarrow 18 \rightarrow 39$ in the narrow region. (d) Number of SuperMS modes generated for each layer (partition) with $E_{win}= 0.75\,{\mathrm{eV}}$.}
\end{figure}

A salient feature of SuperMS is its ability to automatically adapt to spatially varying geometries while keeping the number of modes in each partition to a minimum. This feature is illustrated in Fig.~\ref{fig_WNW}, where the transmission is calculated for a wide/narrow/wide nanowire structure with abrupt junctions. Within the energy window $E_{win}$ of $0.75\,\mathrm{eV}$ above the conduction band edge, the wide region with a cross section $W_w = 5\,{\mathrm{nm}}$ carries 14 subbands or modes, whereas the narrow region with a cross section $W_n = 2\,{\mathrm{nm}}$ carries 1 mode. The effective masses along the $x, y$, and $z$ directions are 0.19, 0.19, and 0.91, respectively, in units of the free electron mass.

Accurate calculation of the transmission through such an abruptly varying structure requires a substantially larger number of modes in the vicinity of the junction to account for reflection at the abrupt interfaces. In the conventional single-cell MS method, this requires manually increasing the number of modes near the junction. As illustrated in Fig.~\ref{fig_WNW}, the conventional MS result deviates greatly from the real-space solution if the numbers of modes in each region are kept to 14 and 1 for the wide and narrow regions, respectively. Only when the numbers of modes on the wide and narrow sides of the junction are manually increased to 270 and 39, respectively, corresponding to $E_{\mathrm{win}}=10\,\mathrm{eV}$, does the calculated transmission become close to the real-space solution. Note that the real-space matrix sizes are 841 and 121, respectively. 

SuperMS is far superior to conventional MS in that (1) a much smaller number of modes is needed near the junction; (2) the junction modes are generated automatically rather than added manually; and (3) the quality of the generated SuperMS modes is still better than that of the manually added modes in the conventional MS method in terms of their ability to faithfully reproduce the real-space results. These are clearly illustrated in Fig.~\ref{fig_WNW}. In this example, a simple layer-by-layer partitioning is employed in SuperMS, with each layer corresponding to a partition. In the narrow region, the number of SuperMS modes increases from 1 to 7 within approximately $1\,{\mathrm{nm}}$ of the junction, whereas in the wide region, it increases from 14 to 16, indicating that the narrow region is more sensitive to the abrupt change in geometry. The spatial distribution of the number of SuperMS modes is shown in Fig.~\ref{fig_WNW}(d). Surprisingly, with only a few additional modes automatically generated around the abrupt junction, the transmission calculated by SuperMS nearly perfectly overlaps with the real-space result. In contrast, the transmission calculated by the conventional MS method still exhibits a slight discrepancy from the real-space result even when the number of junction modes on the wide side is manually increased to 270, as shown in Fig.~\ref{fig_WNW}(c). The huge difference in the number of modes required and the resulting accuracy between the two methods is noteworthy.

\begin{figure}[tb]
\includegraphics[width=\columnwidth]{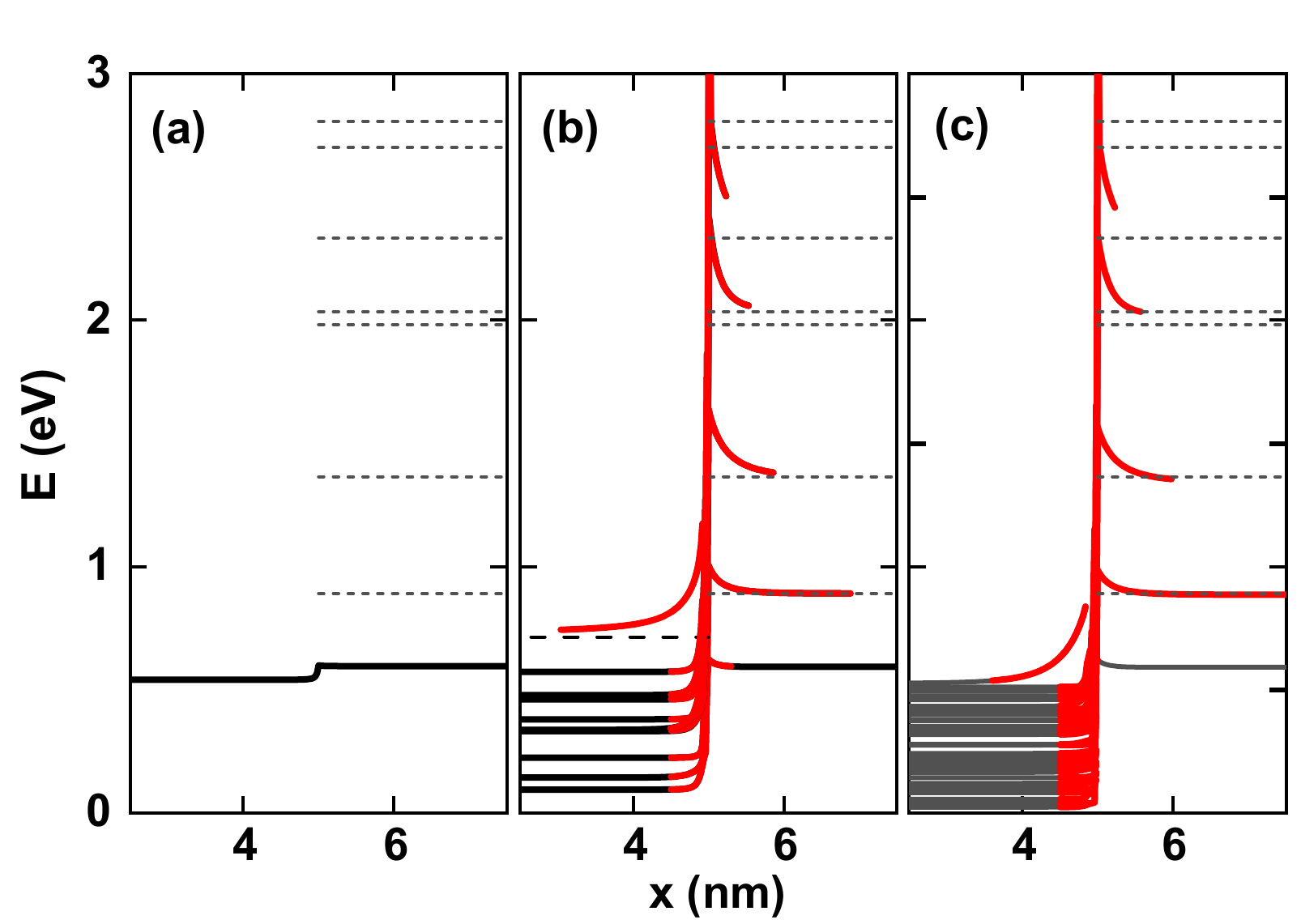}
\caption{\label{fig_virtual_barrier} Quasi-subband profiles of the nanowire structure of Fig.~\ref{fig_WNW} for wide region widths of (a) $2.1\,{\mathrm{nm}}$, (b) $5\,{\mathrm{nm}}$, and (c) $10\,{\mathrm{nm}}$. The width of the narrow region is fixed at $2\,{\mathrm{nm}}$. The black and red solid lines represent the quasi-subbands calculated by SuperMS. The dotted lines in (b) and (c) represent the regular subband energy levels of the narrow nanowire, whereas the dashed line in (b) represents the regular subband energy level immediately above the topmost transport mode in the wide region. In (a)–(c), the black solid lines coincide with the regular nanowire subbands away from the junction, whereas the red solid lines in (b) and (c) represent additional junction modes automatically generated by SuperMS.}
\end{figure}

A unique and striking feature of SuperMS is the emergence of a virtual barrier at the junction in the quasi-subband profiles as a few additional junction modes are automatically generated. Figure~\ref{fig_virtual_barrier} illustrates this feature for the W/N/W structure of Fig.~\ref{fig_WNW}. The quasi-subbands are calculated as follows: While the regular subbands at the $i$-th layer of the structure are calculated as the eigenvalues of
\begin{equation}
    H_k(i) = H_{ii}+e^{ika}H_{i,i+1}+e^{-ika}H^{+}_{i,i+1},
    \label{eq_Hki}
\end{equation}
the quasi-subbands are calculated as the eigenvalues of
\begin{equation}
    h_k(i)=U_i^\dagger H_k(i) U_i,    
    \label{eq_quasi_subband}
\end{equation}
evaluated at $k = 0$ for the effective-mass Hamiltonian. In Eq.~(\ref{eq_Hki}), it is implied that, at the junctions of the W/N/W structure, $H_k(i)$ is constructed by periodically repeating the cross-section of the $i$-th layer.

Figure~\ref{fig_virtual_barrier} shows the quasi-subbands as the width $W_{w}$ of the wide region is increased from $2.1\,{\mathrm{nm}}$ to $5\,{\mathrm{nm}}$ to $10\,{\mathrm{nm}}$, while the width $W_{n}$ of the narrow region is kept fixed at $W_{n}=2\,{\mathrm{nm}}$. Except in the immediate vicinity of the junction, the quasi-subbands coincide with regular subbands (black solid lines in Fig.~\ref{fig_virtual_barrier}), since the transformation matrices $U_i$ remain essentially unchanged between adjacent layers sufficiently far from the junction. In Fig.~\ref{fig_virtual_barrier}, when $W_w = 2.1\,{\mathrm{nm}}$, which is only slightly larger than $W_n$, neither a virtual barrier nor additional junction modes appear. As $W_w$ increases to $5\,{\mathrm{nm}}$, however, additional modes are automatically generated around the junction (solid red lines in Figs.~\ref{fig_virtual_barrier}(b) and (c)), giving rise to a virtual barrier higher than $3\,{\mathrm{eV}}$. 

Interestingly, away from the junction, these additional modes approach or coincide with the discrete subband energy levels of the respective regions, as seen in Fig.~\ref{fig_virtual_barrier}. Specifically, on the narrow side, the first and second additional modes converge to and coincide with the first and second subband energy levels of the narrow region, respectively, and the third additional mode approaches the third subband energy level and so forth. On the wide side, the additional mode also approaches the energy level above the topmost transport mode in the wide region. A similar virtual barrier formation is observed for $W_{\mathrm{w}}=10\,{\mathrm{nm}}$.

\begin{figure}[tb]
\includegraphics[width=\columnwidth]{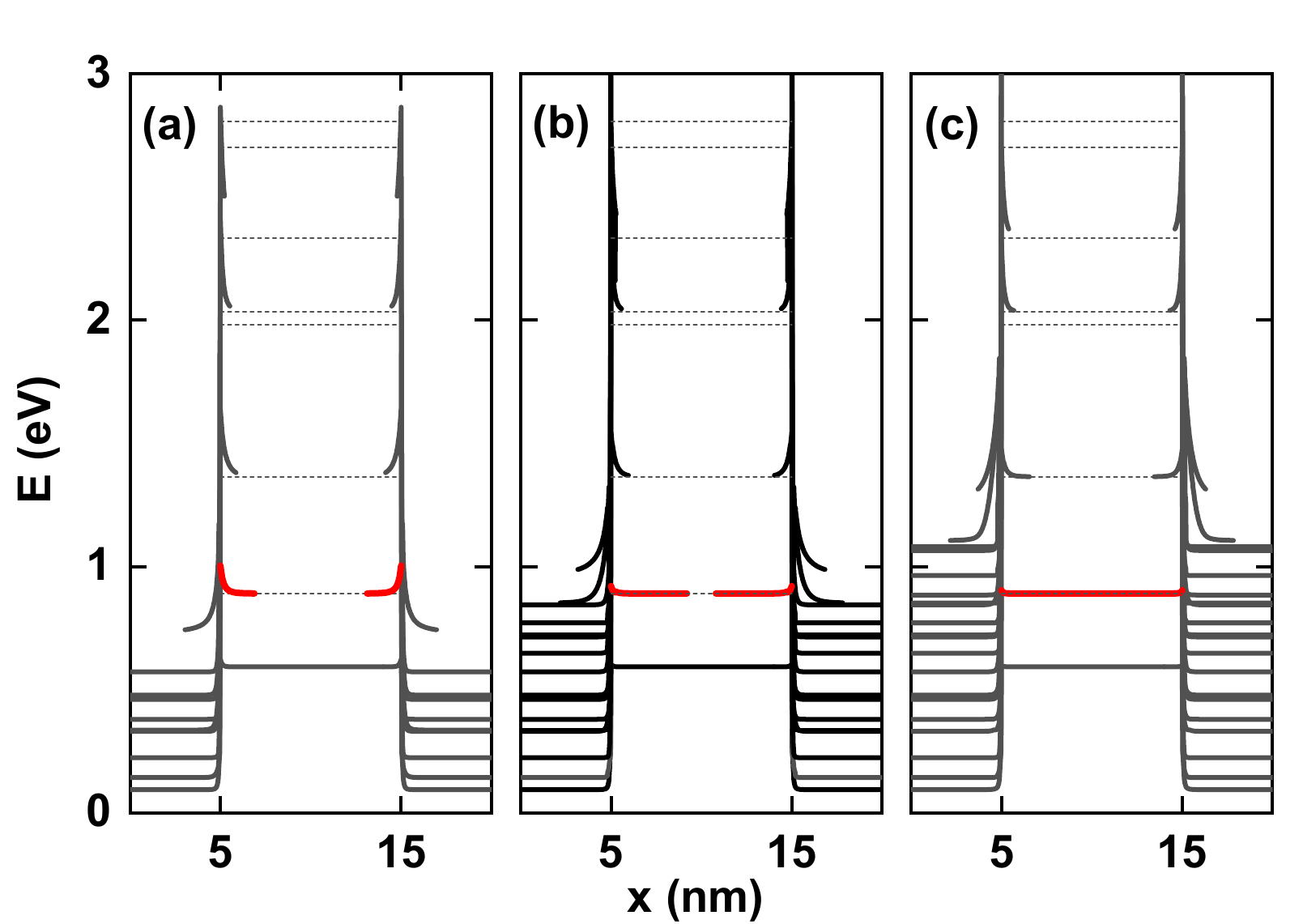}
\caption{\label{fig_virtual_barrier_progress} Evolution of the quasi-subband profiles of the W/N/W nanowire structure of Fig.~\ref{fig_WNW}, with $W_w = 5.0\,{\mathrm{nm}}$ and $W_n = 2.0\,{\mathrm{nm}}$, as the prescribed energy window $E_{win}$ in SuperMS is increased from (a) $0.5$ to (b) $0.75$ and to (c) $1.0\,{\mathrm{eV}}$. The evolution of the additional modes as $E_{win}$ is increased is highlighted in red. The solid and dotted lines have the same meaning as in Fig.~\ref{fig_virtual_barrier}. }
\end{figure}

Figure~\ref{fig_virtual_barrier_progress} shows the evolution of the quasi-subband profiles as $E_{win}$ is enlarged, from $0.5$ to $0.75$ to $1.0\,{\mathrm{eV}}$ above the conduction band edge. As $E_{win}$ increases from $0.5$ to $0.75\,{\mathrm{eV}}$, the additional modes initially localized near the junctions extend toward the center of the narrow region. As $E_{win}$ is further increased to $1.0\,{\mathrm{eV}}$, the two additional modes extending from opposite ends of the narrow region merge to form a transport channel. This observation suggests that the automatically generated junction modes in fact originate from physical transport modes that adapt to the rapidly varying geometry near the junctions, giving rise to the virtual barrier. The virtual barrier may be conceptually related to the quantum access resistance, arising from the mismatch between the modes in the wide and narrow regions~\cite{Laux2002,Venugopal2004,KimKyoungYeon2025}.

In summary, SuperMS automatically generates only a few additional modes to accommodate spatial variations in geometry, yet these modes reproduce the real-space results more faithfully than the considerably larger set of modes employed in the conventional MS method. This automatic adaptability, which keeps the number of modes in each partition close to the minimum required for accurate transport simulations, is fundamental to the ability of SuperMS to achieve real-space accuracy with mode-space efficiency.

\subsubsection{\label{subsec_adapt_barrier}Adaptability to changes in the physical environment}

\begin{figure}[tb]
\includegraphics[width=\columnwidth]{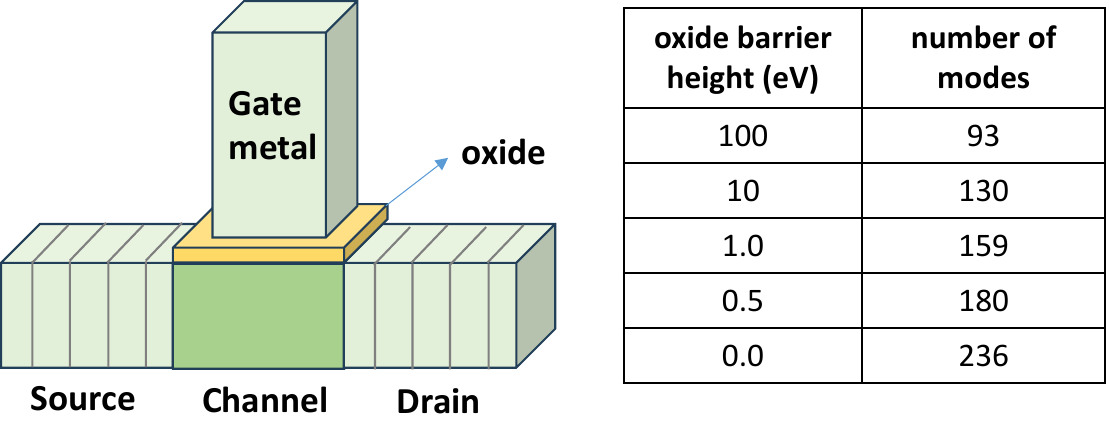}
\caption{\label{fig_oxide_barrier} Schematic of a three-terminal device structure (left) and the number of SuperMS modes generated in the channel (junction) region as a function of the oxide barrier height (right). The corresponding real-space Hamiltonian dimension of the channel region is 13,824. The nanowire has a cross section of $5\times5\,{\mathrm{nm}}^2$, and the source, drain, and channel regions each have a length of $5\,{\mathrm{nm}}$. The gate metal has a length of $3\,{\mathrm{nm}}$. $E_{win}$ for the SuperMS modes is fixed at $0.8 \,\mathrm{eV}$.}
\end{figure}

SuperMS adapts not only to spatial variations in geometry but also to changes in the physical environment, such as variations in barrier height modulating the wave function overlap across the barrier. As an example, we consider the three-terminal structure shown in Fig.~\ref{fig_oxide_barrier}, where the gate terminal is separated from the channel region by an oxide barrier of height $V_{\mathrm{ox}}$. In what follows, we demonstrate how SuperMS automatically adjusts the number of modes as the gate oxide barrier height varies while the device geometry remains unchanged.

The entire three-terminal structure is treated as a supercell. We employ conventional layer-by-layer partitioning for the source, drain, and gate regions, while treating the entire channel region as a single partition. Either the molecule-like boundary condition ($W=0$) or periodic boundary conditions may be imposed on the supercell. In the limit of $V_{\mathrm{ox}}=\infty$, a hard wall separates the channel and gate regions, whereas for $V_{\mathrm{ox}}=0$, no barrier exists between them. Considering the effect of quantum confinement, the number of modes in the channel region, $n_{\mathrm{ch}}$, is expected to be smallest in the former case and largest in the latter. This behavior is indeed captured by SuperMS. As shown in Fig.~\ref{fig_oxide_barrier}, $n_{\mathrm{ch}}$ increases from 93 to 236 as $V_{\mathrm{ox}}$ decreases from 100 to $0\,\mathrm{eV}$. Note that $n_{\mathrm{ch}}$ is determined automatically by SuperMS. This example illustrates the intrinsic ability of SuperMS to adapt to changes in the physical environment, in this case, the oxide barrier height that modulates the wave function overlap. Such adaptability cannot be achieved in the conventional MS framework. Indeed, even defining modes in the channel region is difficult within the conventional MS framework, as it relies on a periodic unit cell that cannot be identified in this case.  In Sec.~\ref{sec_validation}, it will be demonstrated that, even as the oxide barrier height is varied widely, both the transmission and the local density of states (LDOS) calculated by SuperMS are in excellent agreement with the corresponding real-space results. 

\subsubsection{\label{subsec_adapt_rapid}Adaptability to rapidly varying potentials}

\begin{figure}[tb]
\includegraphics[width=\columnwidth]{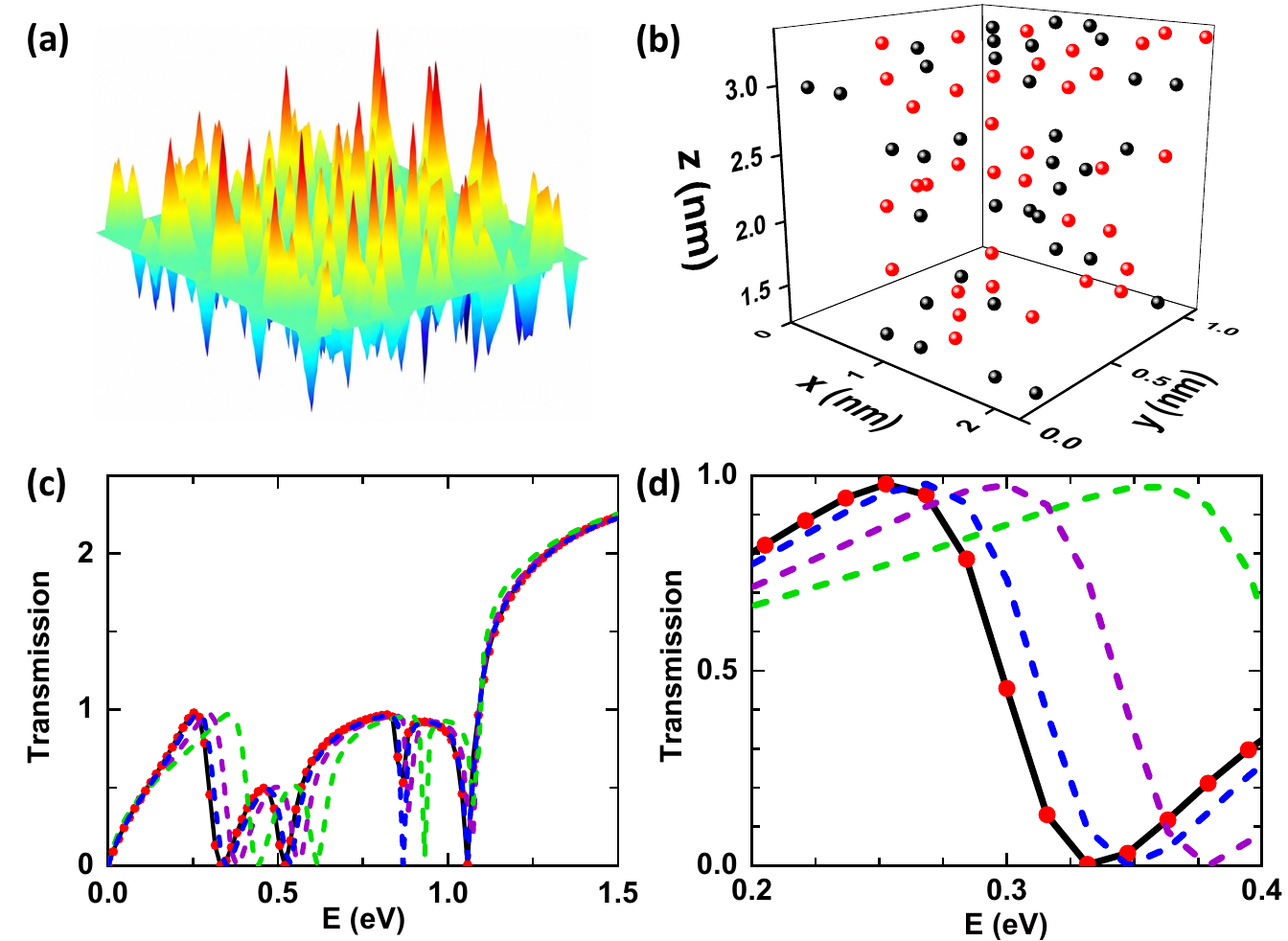}
\caption{\label{fig_rapid_potential}(a) Schematic illustration of a rapidly varying potential landscape. (b) Spatial distribution of the positions in three dimensions at which random potential values of $+V_a$ (red spheres) or $-V_a$ (black spheres) are assigned. (c) Calculated transmission through a nanowire with the three-dimensional random potential profile shown in (b), with $V_a=50\,{\mathrm{eV}}$. (d) Magnified view of (c). In (c) and (d), the black solid lines represent the real-space results, the red dots represent the SuperMS results obtained with $E_{\mathrm{win}}=3\,{\mathrm{eV}}$, and the dashed lines represent the conventional MS results obtained with $E_{\mathrm{win}}=50$ (green), $75$ (purple), and $100\,{\mathrm{eV}}$ (blue).}
\end{figure}

When the potential profile varies rapidly in space, the conventional MS method becomes highly inefficient, requiring the use of the real-space method instead~\cite{Martinez2007,Martinez2009}. In contrast, SuperMS can accommodate arbitrary potential profiles exactly as the real-space method does, while retaining the efficiency of the mode-space approach. Figure~\ref{fig_rapid_potential} illustrates an extreme example in which very sharp potential peaks are randomly distributed within a small 3D region. Specifically, potential peaks of amplitude $V_a =\pm 50\,{\mathrm{eV}}$ are crowded within a region of dimensions $1.16\times2.61\times2.01\,\mathrm{nm}^3$, with an average separation of $0.44\,\mathrm{nm}$ between the peaks. This example is inspired by a model for cation-disordered crystalline InGaZnO, where Ga and Zn cations are randomly switched with each other, giving rise to sharp potential peaks of several tens of electron volts~\cite{ShinIEDM2024}. The transmission calculated in real space exhibits complex behavior as a function of energy. For the real-space calculation, the device is uniformly divided into layers, where each cross-section has a $216\times216$ Hamiltonian matrix after discretizing a 3D parabolic effective-mass Hamiltonian with an isotropic effective mass of $0.2$.

When conventional MS is applied to such an extremely rapidly varying potential profile, its effectiveness, measured by the number of modes used to reproduce the real-space result, greatly diminishes. The modes in each layer are obtained by solving the cross-sectional eigenvalue problem, as usual. As shown in Fig.~\ref{fig_rapid_potential}, even with an energy window as large as $E_{\mathrm{win}}=75$ eV and 135 modes per cross-section, the transmission calculated using the conventional MS method deviates substantially from the real-space result. Only when $E_{\mathrm{win}}$ is increased to $100\,{\mathrm{eV}}$, yielding 193 modes per cross-section, does the transmission approach the real-space result. This number of modes is only slightly smaller than the real-space Hamiltonian dimension of 216. Considering the computational overhead associated with mode construction, there is no point in using conventional MS in this case. 

In sharp contrast, when SuperMS is applied to the same problem, the number of generated modes is surprisingly small: only 7-8 modes per cross-section with an $E_{win}$ of $3\,{\mathrm{eV}}$. Nevertheless, it achieves excellent agreement with the real-space calculation, with the resulting transmission curves nearly perfectly overlapping, as shown in Fig.~\ref{fig_rapid_potential}. Note that this example device with a flat potential profile supports 3 transport modes within the energy window of $3\,{\mathrm{eV}}$. Only 4-5 additional modes are automatically generated by SuperMS to account for the rapidly varying potential, and these modes are sufficient to accurately reproduce the real-space result. More notably, as demonstrated in Fig.~\ref{fig_rapid_potential}(d), the conventional MS method still exhibits noticeable discrepancies even when 193 out of a total of 216 modes are retained. Because the computation time scales as $O(N^3)$, reducing the mode count from 216 to 7–8 yields a computational speed-up of roughly four orders of magnitude in this example.

The results in this Section highlight a key feature of SuperMS: the modes required for accurate transport simulations emerge naturally from the global physical states, without prior knowledge of the local transport characteristics. This feature greatly simplifies the treatment of devices with complex geometries and current paths, as demonstrated in the following sections.

\begin{figure}[tb]
\includegraphics[width=0.8\columnwidth]{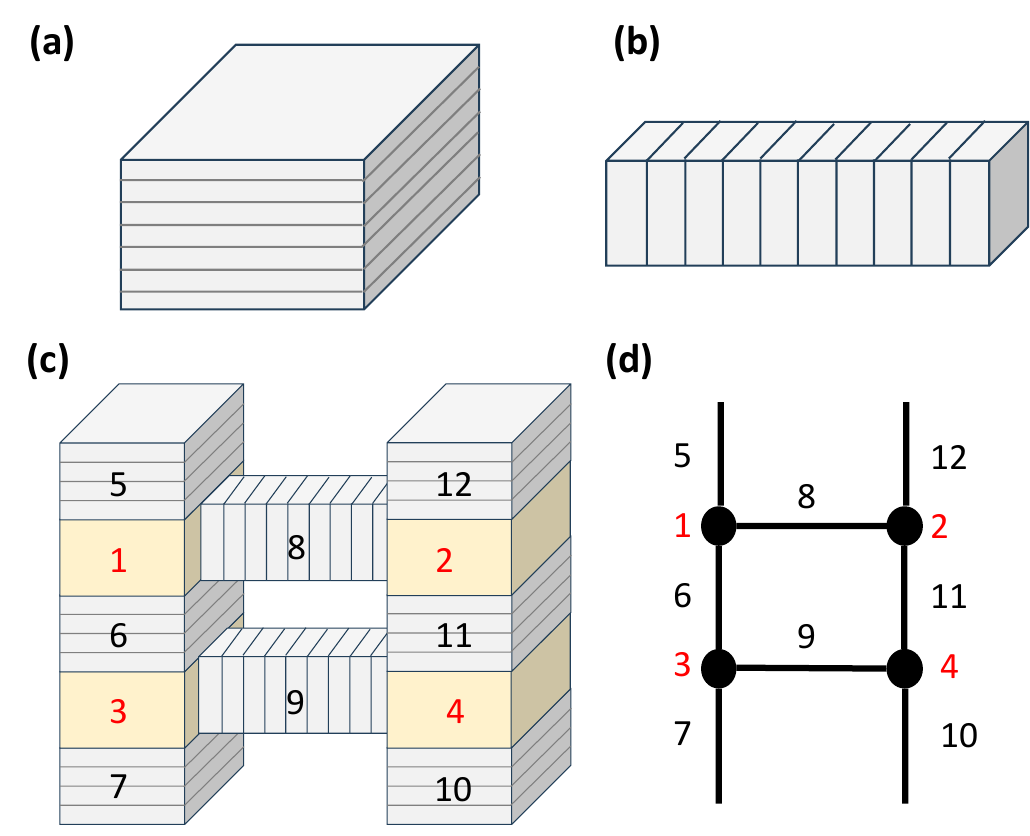}
\caption{\label{fig_coupled_RGF}(a) Building block representing a source/drain region. (b) Building block representing a nanosheet bridge. (c) An NSFET structure constructed by connecting the source/drain and bridge blocks. (d) Node–edge representation of the structure in (c), with the nodes and edges labeled in red and black, respectively.}
\end{figure}

\section{\label{sec_coupledRGF}Coupled RGF Scheme}

The real-space-like partitioning flexibility of SuperMS allows it to be readily applied to nanosheet device structures, as illustrated in Fig.~\ref{fig_coupled_RGF}. For a top-contacted device, in which current enters and exits through the top of the device, a nanosheet structure can be constructed by connecting the building blocks representing the source/drain regions and the nanosheet bridges, as shown in Fig.~\ref{fig_coupled_RGF}. For efficient Green’s function (GF) calculations in such structures, we have developed what we call the coupled recursive Green’s function (RGF) scheme. In this scheme, junction blocks 1–4 are designated as “nodes,” while the remaining blocks connected to the nodes are designated as “edges,” as illustrated in Fig.~\ref{fig_coupled_RGF}(c) and (d). In the coupled RGF scheme, a node or an edge block may comprise one or more SuperMS partitions.

We first calculate both the retarded and lesser GFs of the individual isolated edge blocks using the standard RGF method~\cite{Svizhenko2002}. Using the Dyson equations, these isolated edge-block GFs are folded onto the node blocks to which they are connected. Since the resulting effective system of node blocks has a block-tridiagonal structure with two nodes per diagonal block, the node GFs can also be calculated using the RGF method. The node GFs thus obtained are the global GFs of the entire coupled system. Finally, these node GFs are used to update the GFs of the edge blocks connecting pairs of nodes. The coupled RGF scheme is particularly effective for quantum transport simulations of NSFETs.

The coupled RGF scheme is closely related to previously developed domain decomposition and modular RGF~\cite{Drouvelis2006,Rotter2000}, but is specifically tailored to nanosheet device structures in this work. Technical details are provided in Appendix~\ref{appendix}.

\section{\label{sec_validation}Validation against real-space solutions}

We have already demonstrated in Figs.~\ref{fig_WNW} and \ref{fig_rapid_potential} that, even with a much smaller number of modes than in the conventional MS method, SuperMS achieves significantly closer agreement with the real-space solution. In this section, we further validate SuperMS for devices with more complex geometries, namely, scaled-down versions of the two example devices considered in the following Section. We directly compare the real-space and SuperMS results for transmission, local density of states (LDOS), and spatially resolved current distribution. Note that the direct comparison of transmission and LDOS provides a more fundamental and stringent validation of SuperMS than the comparison of current and charge alone, as the former quantities underlie the calculation of the latter.

\begin{figure}[tb]
\includegraphics[width=\columnwidth]{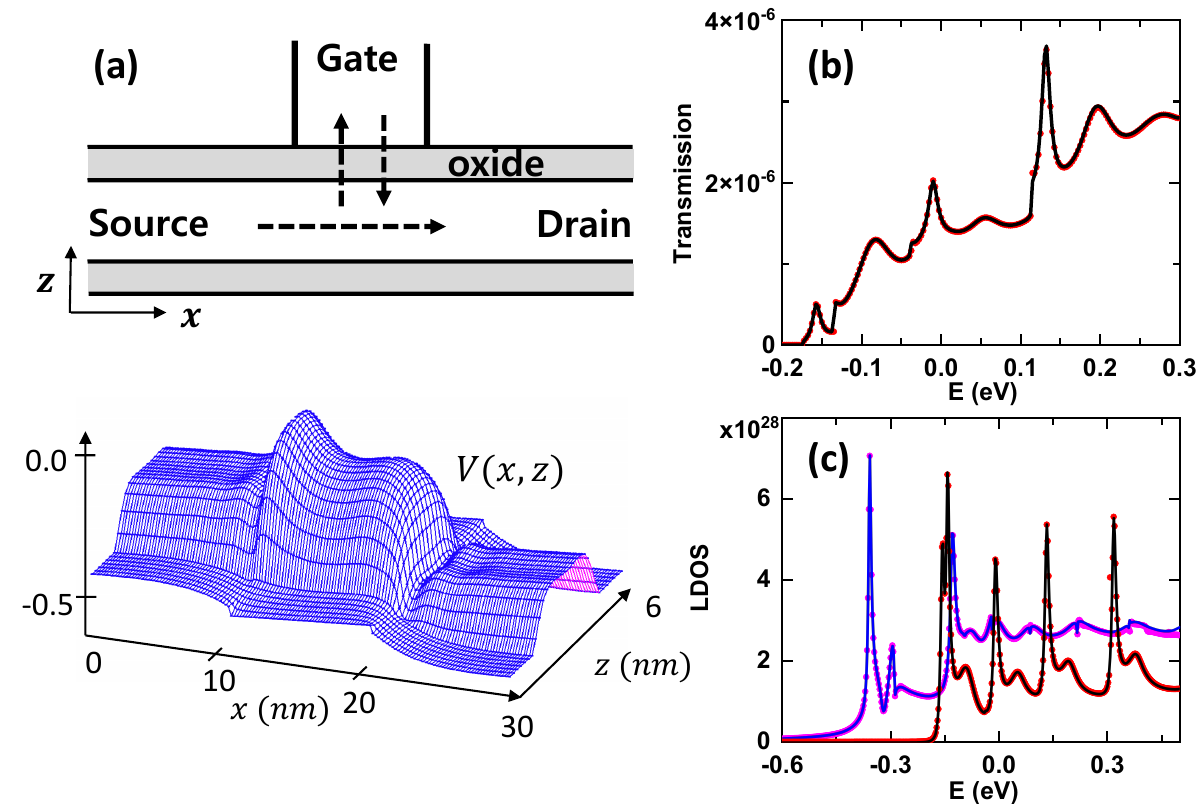}
\caption{\label{fig_validation_GL}(a) Schematic of a two-dimensional three-terminal device and the potential profile $V(x,z)$ used for the transmission and LDOS calculations. Potential is in volts. (b) Calculated transmission from the source to the gate terminal for $\Delta E_C = 3\,{\mathrm{eV}}$. (c) LDOS for $\Delta E_C = 3\,{\mathrm{eV}}$ (black and red) and $\Delta E_C = 0\,{\mathrm{eV}}$ (blue and purple). The LDOS profiles are calculated at the center of the channel and given in $m^{-3}$. In (b) and (c), the solid lines represent the real-space results, whereas the dots represent the SuperMS results.}
\end{figure}

Firstly, we verify the SuperMS results against the real-space results in a three-terminal configuration. Since real-space simulations of three-dimensional devices with characteristic lengths of several tens of nanometers are computationally prohibitive, we consider a two-dimensional device with the potential profile shown in Fig.~\ref{fig_validation_GL}(a). The gate terminal is assumed to be metallic, with its conduction band minimum located $1\,{\mathrm{eV}}$ below the Fermi level. The conduction band offset $\Delta E_C$ between the silicon channel and oxide is assumed to be $3\,{\mathrm{eV}}$. The transmission from the source to the gate terminal is due to quantum tunneling and is of the order of $10^{-6}$, as shown in Fig.~\ref{fig_validation_GL}(b). It is notable that the SuperMS results faithfully reproduce the real-space solution, even down to fine details and at such an extremely low transmission level. We have also calculated the LDOS at the center of the junction region. Figure~\ref{fig_validation_GL}(c) shows excellent agreement between the SuperMS and real-space results. For comparison, we also consider the case of $\Delta E_C = 0$, corresponding to the absence of a barrier between the channel and the gate terminal. With the barrier removed, electronic states from the gate terminal extend into the junction region, giving rise to the LDOS profiles shown in Fig.~\ref{fig_validation_GL}(c). Again, the SuperMS and real-space results exhibit excellent agreement, even in the finest details.

\begin{figure}[tb]
\includegraphics[width=\columnwidth]{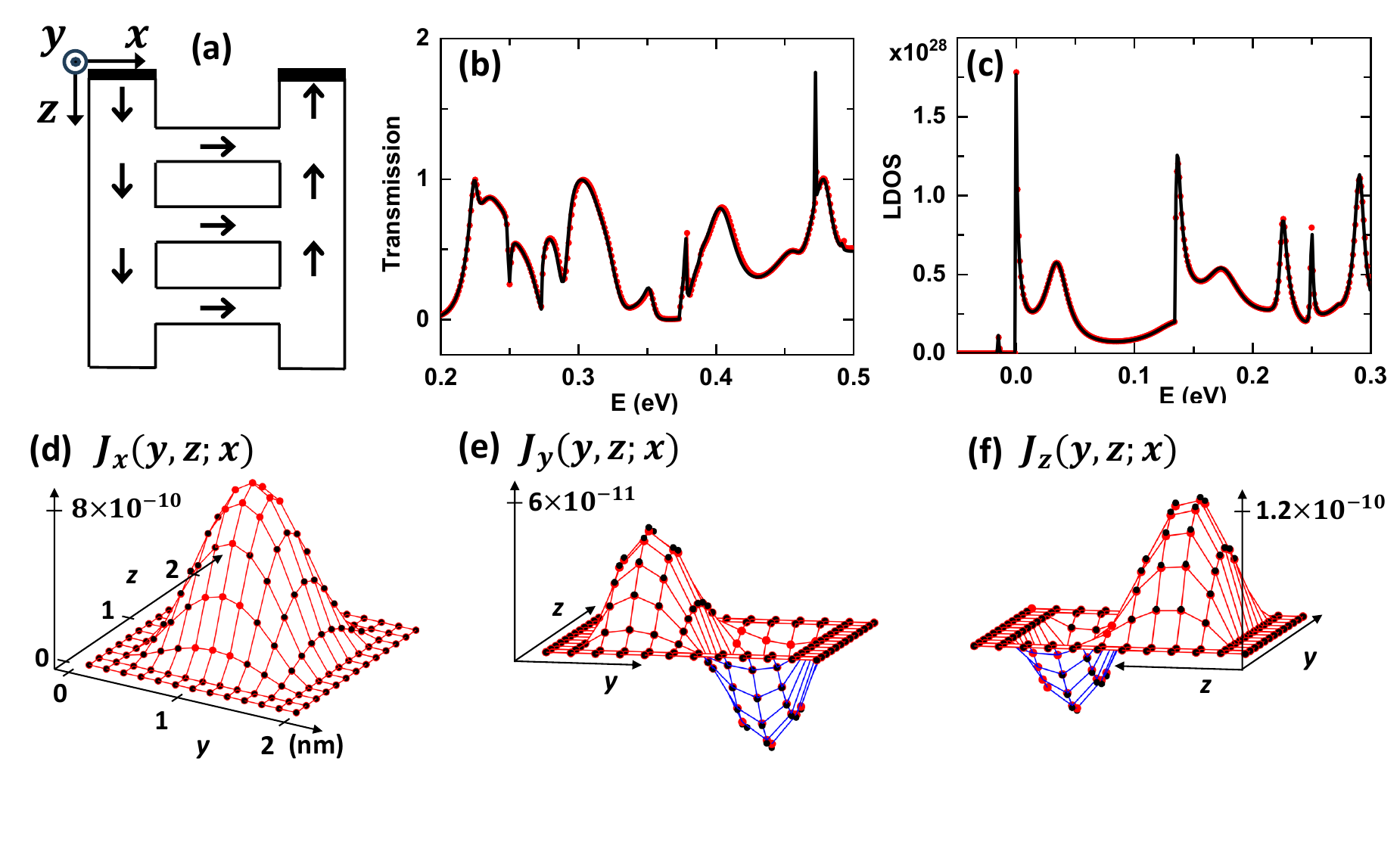}
\caption{\label{fig_validation_NSFET}(a) Three-stack NSFET structure used for the validation. The characteristic dimensions of the source/drain regions and nanosheet bridges are $4$ and $2\,{\mathrm{nm}}$, respectively. (b) Calculated transmission from the source (top left) to the drain (top right). (c) LDOS calculated at a cross section in the bottom left junction. (d)-(f) Spatially resolved current distribution at the first cross section of the topmost bridge, with its three components, (d) $J_x (y,z; x)$, (e) $J_y (y,z;x) $, and (f) $J_z(y,z;x)$, displayed separately. A self-consistent potential profile is assumed for the current distribution calculation, and the unit of the current components is the ampere. In (b)-(f), the real-space results are shown in black and the SuperMS results in red.}
\end{figure}

Second, we consider a three-stack NSFET, as shown in Fig.~\ref{fig_validation_NSFET}(a). To make real-space calculations computationally feasible, the dimensions of the nanosheet bridges are limited to $2\,\mathrm{nm}$ while those of the source/drain regions are $4\,\mathrm{nm}$. The device is top-contacted. A self-consistent NEGF–Poisson calculation is performed with both the drain and gate voltages set to 0.5 V. The resulting potential profile is used to calculate the transmission, LDOS, and spatially resolved current distribution $\vec{J}(x,y,z)$, as shown in Figs.~\ref{fig_validation_NSFET}(b)-(f). The transmission in Fig.~\ref{fig_validation_NSFET}(b) exhibits complex energy-dependent features, as does the LDOS profile in Fig.~\ref{fig_validation_NSFET}(c). Nevertheless, the real-space and SuperMS results agree remarkably well, reproducing even the fine details of these features.

Figures~\ref{fig_validation_NSFET}(d)-(f) show the spatially resolved current distribution $\vec{J}(x,y,z)$ in the $y$--$z$ plane of the first layer of the topmost bridge, i.e., the interfacial layer between the left junction and the topmost bridge. The $x$, $y$, and $z$ components of the current are displayed separately in the figures. The relative magnitudes and signs of the three components indicate that, as current flows from the junction region into the bridge, it tends to converge toward the center of the bridge. Again, excellent agreement between the real-space and SuperMS results is obtained for all three components.

The LDOS and spatially resolved current distributions shown in Figs.~\ref{fig_validation_GL} and~\ref{fig_validation_NSFET} require an inverse transformation from mode space back to real space. Their accurate match with the full real-space results confirms the robustness of the SuperMS method and further substantiates its real-space equivalence for device simulations.

\section{Example Applications}

Having established the accuracy of SuperMS for both global and local physical quantities, we now apply the method to realistic devices for which direct real-space simulations are computationally prohibitive. In this Section, we showcase the power of SuperMS by solving two computationally demanding, large-scale three-dimensional problems: the calculation of gate leakage current in a GAA device and the simulation of a multi-stack NSFET with top contacts. Up to six terminals are involved for the former, and complex current paths are present for the latter, posing great challenges to NEGF calculations. The effective-mass Hamiltonian is employed for both examples, and the devices are oriented such that $x$, $y$, and $z$ directions are along the crystal [110], [1-10], and [001] directions. In this setting, there are two valleys with degeneracies of 2 and 4, which we label as Valley 1 and Valley 2, respectively. The effective masses $m_x, m_y$, and $m_z$ are 0.19, 0.19, and 0.92 for Valley 1 and 0.315, 0.555, and 0.19 for Valley 2~\cite{Rahman2005}.

\subsection{\label{sec_gateleakage}Multiterminal Device: Gate Leakage Calculation}

NEGF calculations of gate leakage are relatively few, mainly because the gate-terminal self-energy renders both the conventional mode-space and standard RGF methods impractical. The inclusion of the gate-terminal self-energy causes nonzero elements of the matrix $\mathbf{A}=E\mathbf{I}-\mathbf{H}-\mathbf{\Sigma}$ to be widely scattered beyond the first off-diagonal blocks in the channel region beneath the gate. Consequently, the block-tridiagonal structure of $\mathbf{A}$ associated with layer-by-layer discretization is lost, making the standard RGF method impractical~\cite{Luisier2008,Wang2009}. More importantly, the conventional MS method cannot be readily applied because the very concept of modes is ill-defined in the channel region, which forms a junction where the gate terminals are coupled to the silicon channel through thin oxide barriers.

\begin{figure}[tb]
\includegraphics[width=0.8\columnwidth]{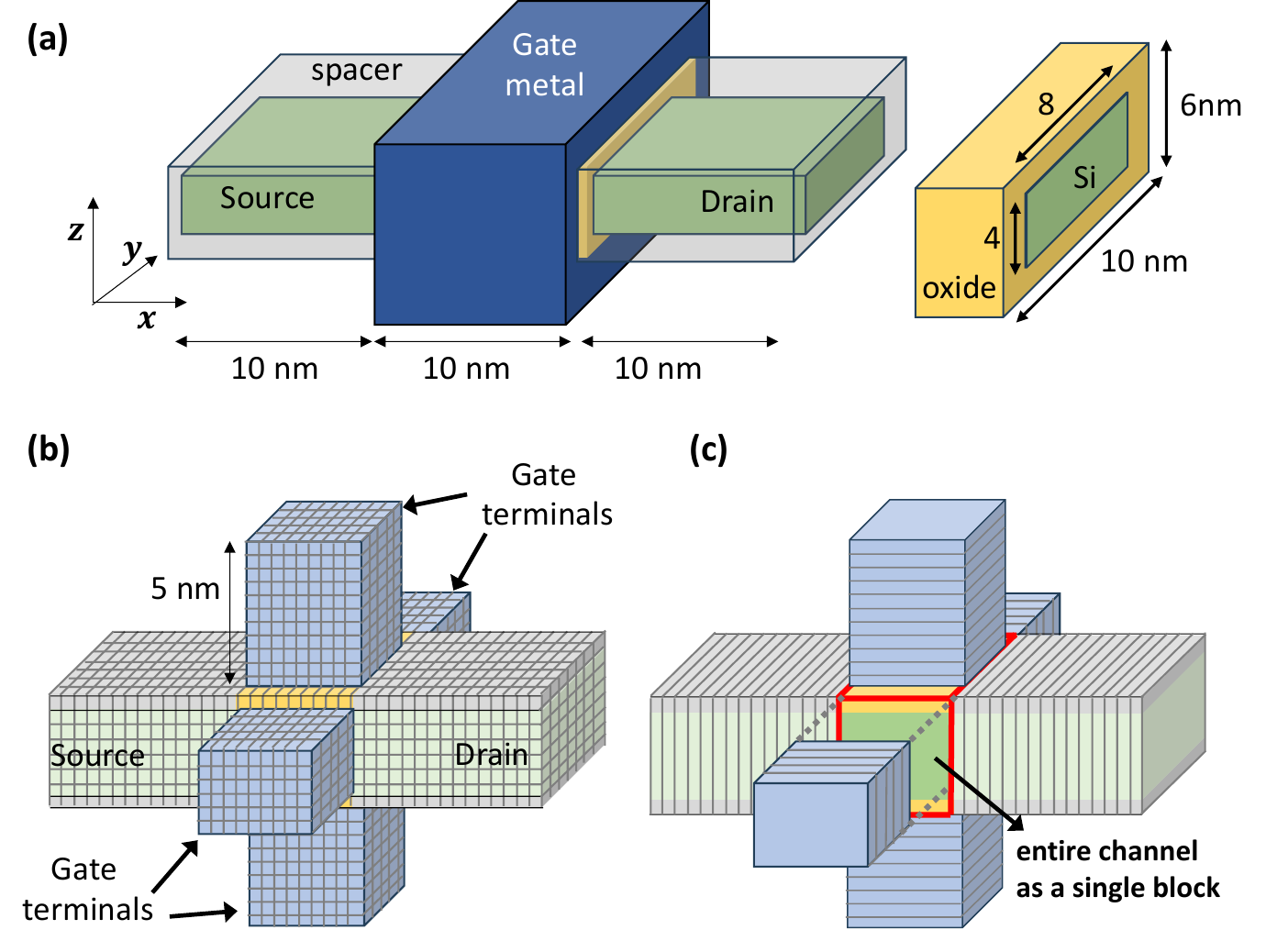}
\caption{\label{fig_GL_device}(a) GAA device considered for the gate leakage calculation. (b) Real-space discretization, and (c) SuperMS partitioning of the device. The entire channel region to which the gate terminals are connected is treated as a single partition, outlined in red in (c).
}
\end{figure}

We note that there exist approaches to circumvent the problem of a non-block-tridiagonal matrix $\mathbf{A}$, either by simply omitting matrix elements beyond the first off-diagonal blocks~\cite{Svizhenko2002,Do2007} or by treating each contact point as an independent carrier reservoir, thereby ignoring interactions with all other contact points or virtual atoms~\cite{ParkHH2018}. For the former approach, it has been shown that omitting the higher-order off-diagonal elements leads to an underestimation of the gate leakage current~\cite{Wang2009}. For the latter approach, it has been argued that the conventional contact model based on semi-infinite leads is idealized and may not adequately represent realistic metal contacts. While this argument has some merit, treating each contact point as an independent reservoir amounts to neglecting the spatially nonlocal components of the contact self-energy. In particular, when an effective-mass Hamiltonian is employed, as in Ref.~\cite{ParkHH2018}, the contact grid points are numerical discretization points within a continuous medium. As the mesh spacing is reduced, the assumption of mutual independence between increasingly close contact points requires physical justification. Therefore, the validity of this local approximation should be established through comparison with more rigorous contact models, particularly for tunneling-dominated transport, and may require phenomenological parameters accounting for the spatial extent of the contact correlations.

\begin{figure}[tb]
\includegraphics[width=\columnwidth]{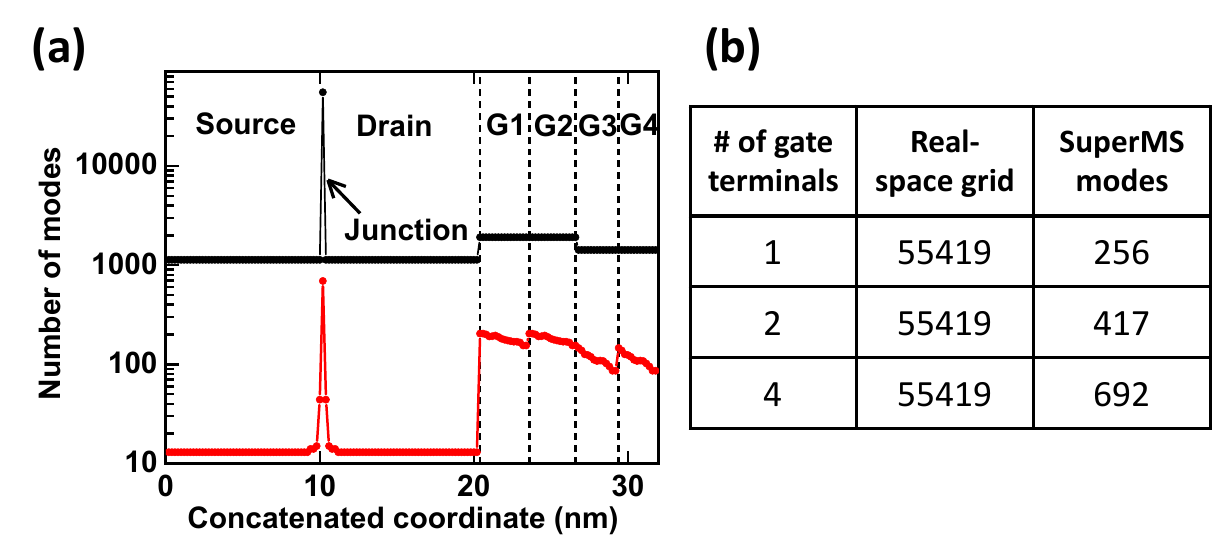}
\caption{\label{fig_GL_modes}(a) Number of SuperMS modes (red dots) and the corresponding number of real-space grid points (black dots) in the various regions of the multiterminal device shown in Fig.~\ref{fig_GL_device}. G1, G2, G3, and G4 denote the four gate terminals. (b) Number of SuperMS modes generated for the junction region (channel region) as the number of gate terminals increases from one to four. The corresponding number of real-space grid points is also listed for comparison.
}
\end{figure}

\begin{figure}[tb]
\includegraphics[width=0.7\columnwidth]{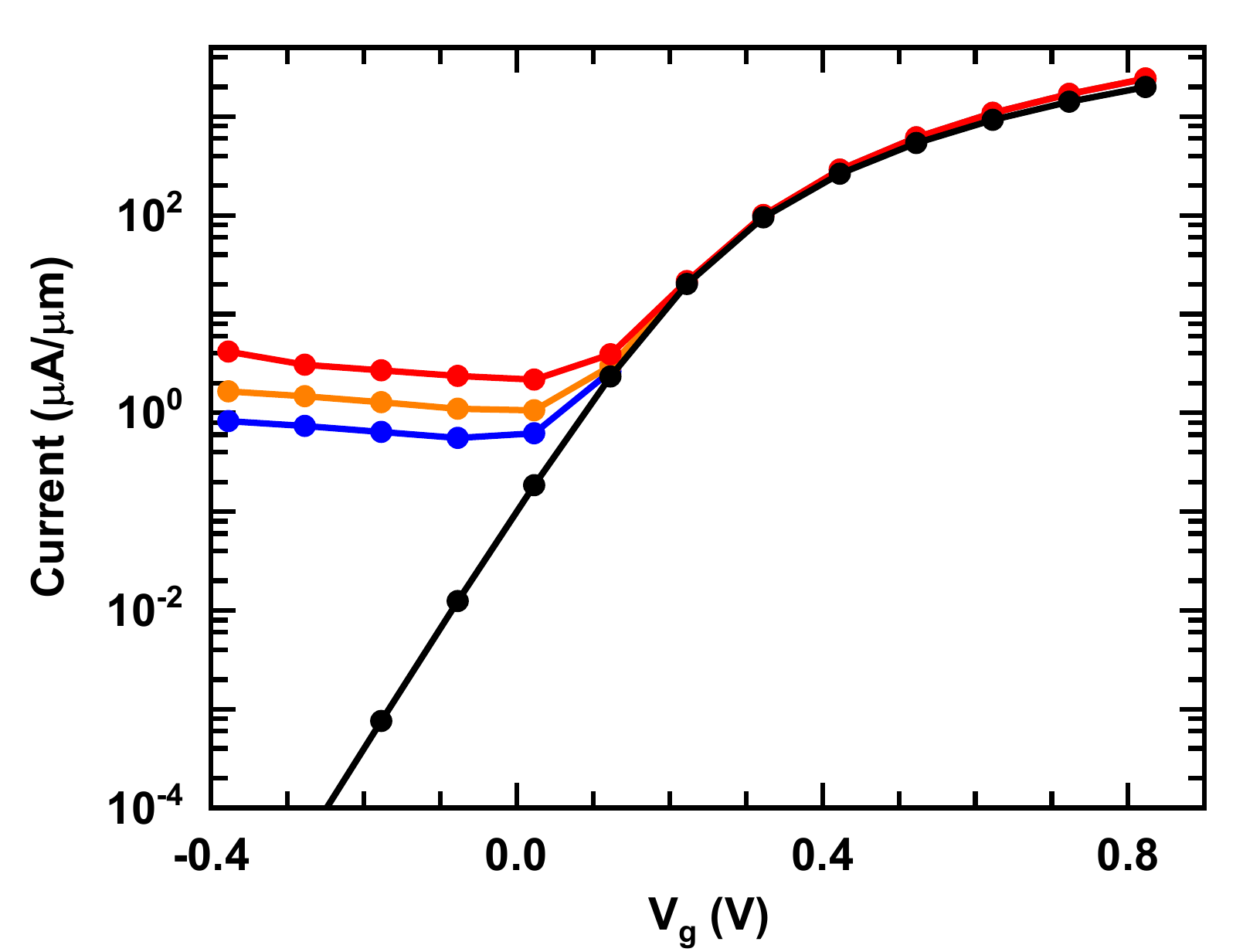}
\caption{\label{fig_GL_IV} Drain currents of the multiterminal device shown in Fig.~\ref{fig_GL_device} for different numbers of gate terminals: single-gate (blue), double-gate (yellow), and four-gate (red) configurations. The drain current of a two-terminal device without gate leakage (black) is shown for comparison. A drain voltage of $0.5\,\mathrm{V}$ is applied.}
\end{figure}

\begin{figure}[tb]
\includegraphics[width=\columnwidth]{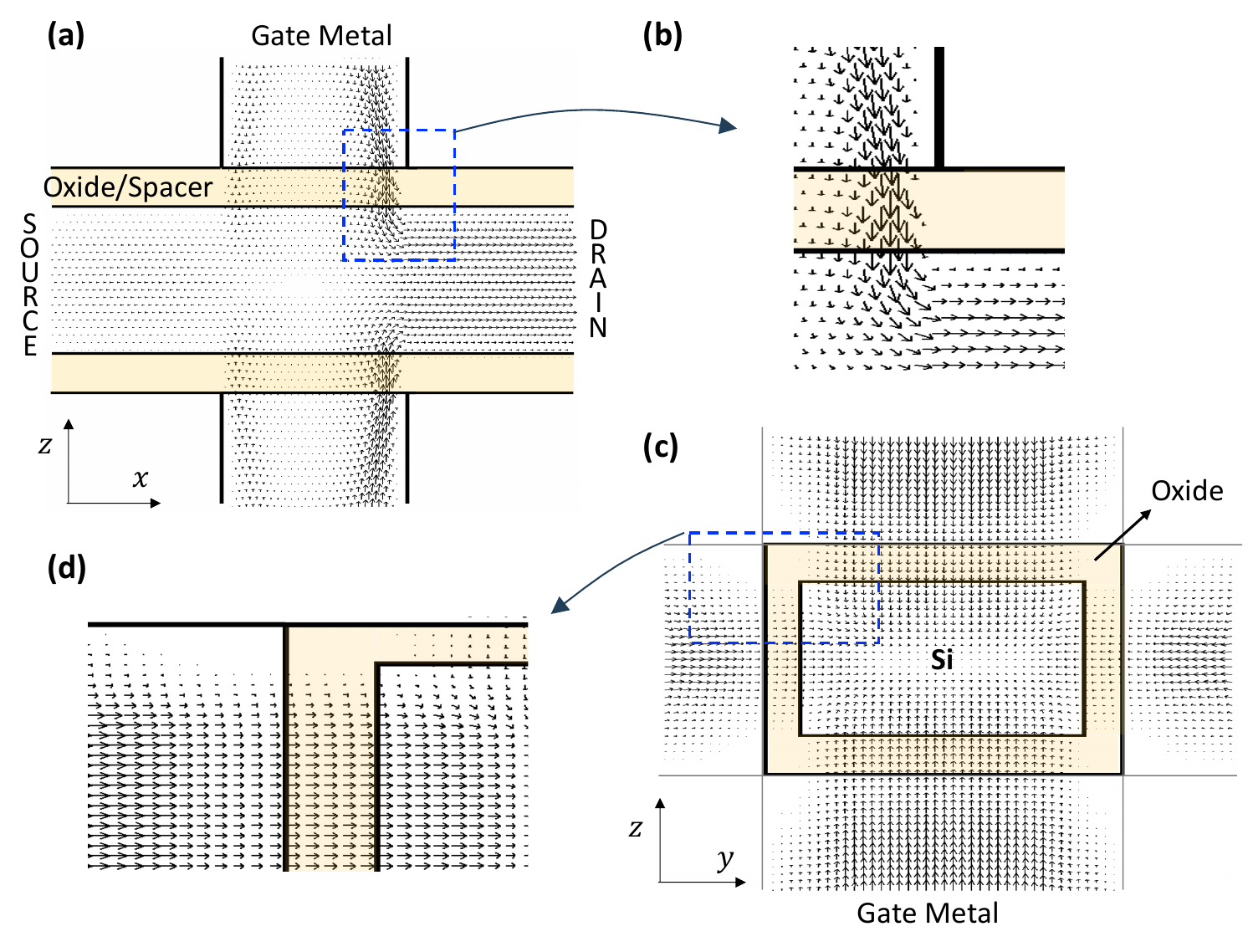}
\caption{\label{fig_GL_Jxyz} Spatially resolved current distribution visualized by arrows: (a) side view in the $x$–$z$ plane, (b) magnified view of a selected region in (a), (c) cross-sectional view in the $y$–$z$ plane at the center of the device, and (d) magnified view of a selected region in (c). The arrows represent the normalized currents. The drain and gate voltages are $0.5\,\mathrm{V}$ and $-0.4\,\mathrm{V}$, respectively.
}
\end{figure}

In this work, we not only fully account for the gate-contact self-energy without neglecting any elements of the matrix $\mathbf{A}$ but also explicitly include gate terminals of finite physical dimensions, as shown in Fig.~\ref{fig_GL_device}(c). Note that, in previous studies~\cite{Luisier2008,Svizhenko2002,Do2007}, the gate-contact self-energy is introduced as an open boundary condition at the oxide–gate-metal interface.

In what follows, we demonstrate the calculation of tunneling current from the source to the gate terminals for a 3D GAA nanowire transistor with a cross section of  $8\times 4\,\mathrm{nm}^2$ and a channel length of $10\,\mathrm{nm}$, as shown in Fig.~\ref{fig_GL_device}(a). The conduction band offset $\Delta E_c$ between the gate oxide and the silicon channel is $3\,\mathrm{eV}$. An isotropic effective mass of $0.5$ is assumed for both the oxide and the gate metal, and to mimic the metallic behavior, the conduction band minimum of the gate metal is assumed to lie $1\,\mathrm{eV}$ below that of the silicon channel. The coupled RGF method is employed to evaluate the Green's functions.

Following the SuperMS procedure described above, we first discretize the entire device, using uniform mesh spacings of $0.2\,\mathrm{nm}$ in the $x$ and $z$ directions and $0.25\,\mathrm{nm}$ in the $y$ direction, as shown in Fig.~\ref{fig_GL_device}(b). We then partition the device as shown in Fig.~\ref{fig_GL_device}(c). In particular, the entire channel region, which constitutes the junction region in this multiterminal structure, is treated as a single SuperMS partition. The source, drain, and gate terminals are naturally partitioned into layers whose normals are aligned with the respective directions of current flow.

The real-space Hamiltonian matrix of the junction region has dimensions of $55{,}419\times55{,}419$. This large Hamiltonian dimension makes the calculation of gate tunneling currents in nanowire transistors particularly challenging using the real-space method. With SuperMS, the Hamiltonian dimension of the entire channel region, or junction block, is reduced to 256 when a single gate terminal is attached to the channel. When gate terminals are attached to all four sides of the channel to simulate a GAA structure, as shown in Fig.~\ref{fig_GL_device}(b), the number of SuperMS modes increases to 692, which is still substantially smaller than the original real-space Hamiltonian dimension. Figure~\ref{fig_GL_modes}(b) shows the number of SuperMS modes as the number of gate terminals is increased from one to four. The automatic adaptability of SuperMS to changes in the physical environment, as described in Sec.~\ref{subsec_adapt_barrier}, accounts for the increase in the number of modes with the number of gate terminals. This behavior is physically reasonable because a larger set of wave functions is required to account for coupling to an increasing number of terminals. As shown in Fig.~\ref{fig_GL_modes}(a), the number of SuperMS modes is approximately two orders of magnitude smaller than the corresponding real-space Hamiltonian dimension throughout the device.

Figure~\ref{fig_GL_IV} shows the drain current of the device shown in Fig.~\ref{fig_GL_device}(a) as the number of gate terminals is increased from one to four, with the four-gate configuration corresponding to the GAA device. The contribution of gate leakage to the OFF-state current is clearly visible. Figure~\ref{fig_GL_Jxyz} shows the spatially resolved current distribution through the oxide. In the OFF state, most of the leakage current enters the channel through the oxide near the drain, as shown in Fig.~\ref{fig_GL_Jxyz}(a), while the current within each gate terminal tends to converge toward its center, as shown in Fig.~\ref{fig_GL_Jxyz}(b). An advantage of explicitly including gate terminals of finite physical dimensions, rather than imposing open boundary conditions directly at the oxide–gate-metal interface, is that the spatial distribution of the gate leakage current can be directly examined.

\begin{figure}[tb]
\includegraphics[width=\columnwidth]{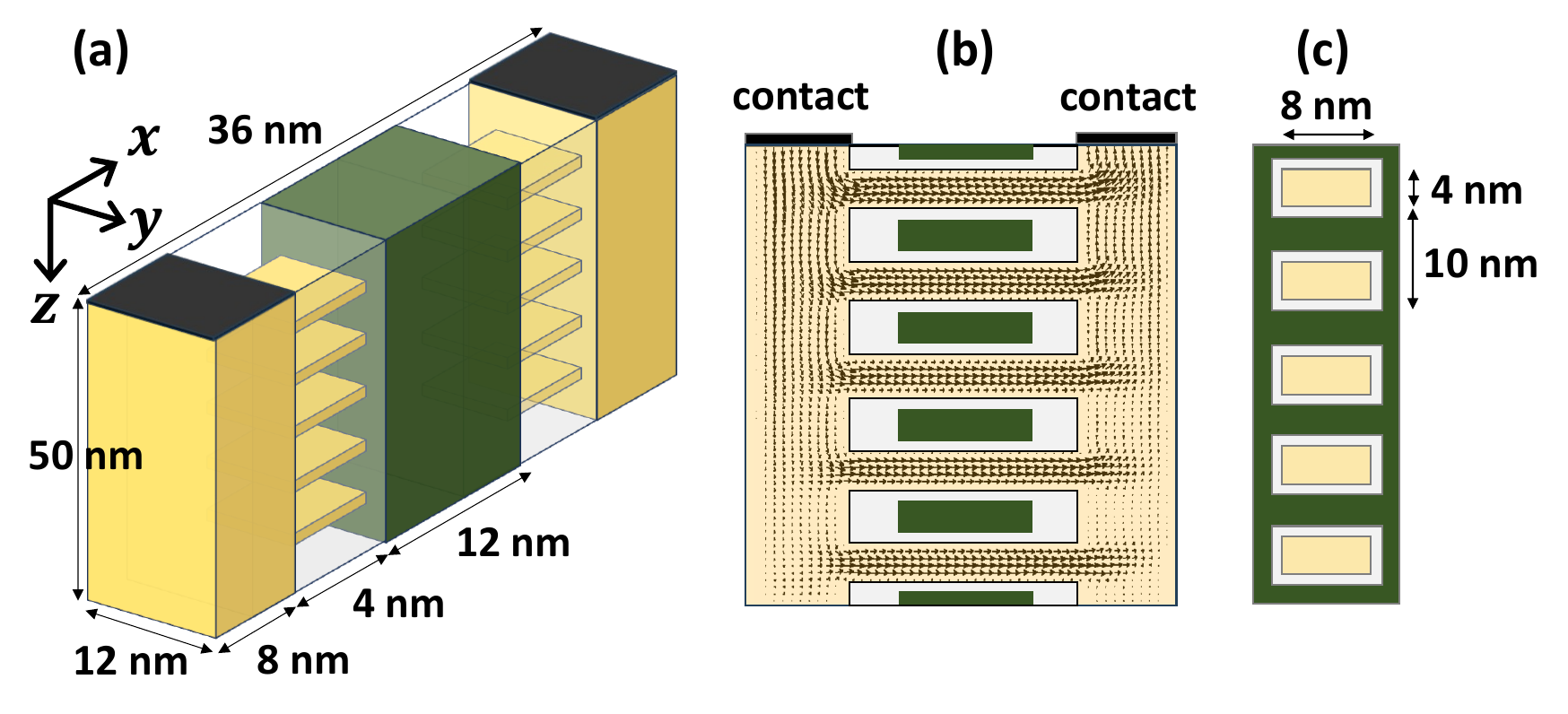}
\caption{\label{fig_nsfet_device}(a) Simulated five-stack NSFET. (b) Side view and (c) cross-sectional view at the midplane of the device. In (b), the calculated spatially resolved current distribution is visualized by arrows, illustrating electron flow from the upper-left contact to the upper-right contact.}
\end{figure}

\subsection{\label{sec_nanosheetFET}Device with complex current paths: Nanosheet FET}

As a demonstration of large-scale three-dimensional quantum mechanical simulations, we consider a five-stack NSFET with overall dimensions of  $36\times12\times50\,\mathrm{nm}^3$, as shown in Fig.~\ref{fig_nsfet_device}(a). The source/drain contacts are positioned on top of the device, resulting in the complex current paths illustrated in Fig.~\ref{fig_nsfet_device}(b). The width and thickness of each nanosheet are 8 and 4 $\mathrm{nm}$, respectively, with a vertical stacking pitch of $10\,\mathrm{nm}$, as shown in Fig.~\ref{fig_nsfet_device}(c). Electron-phonon scattering effects are included through the self-consistent Born approximation (SCBA)~\cite{Jin2006}. To the best of our knowledge, a device of this size with such complex current paths has not previously been simulated using a fully quantum mechanical approach.

\begin{figure}[tb]
\includegraphics[width=\columnwidth]{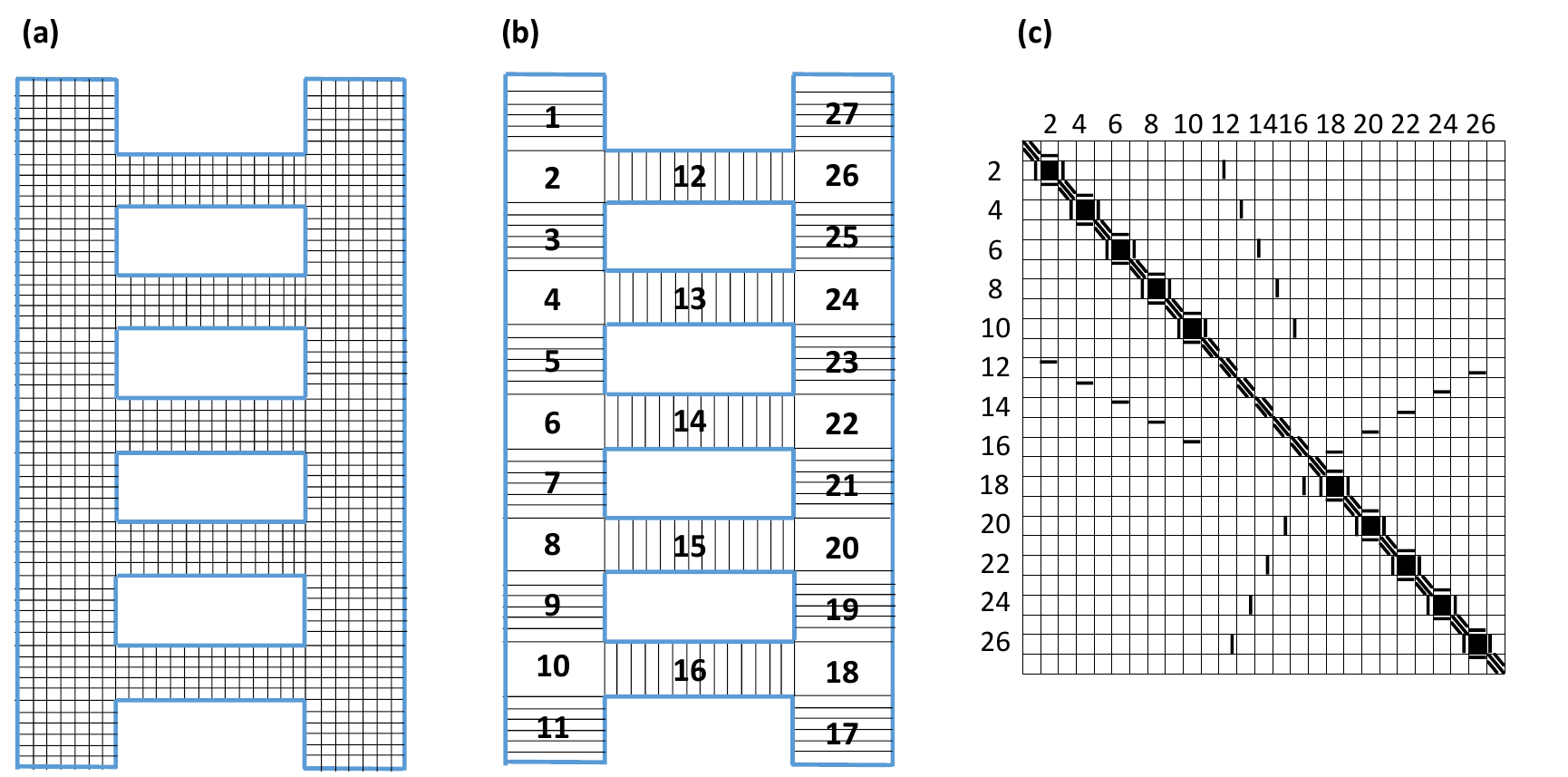}
\caption{\label{fig_nsfet_partition}(a) Real-space grids and (b) SuperMS partitioning of the five-stack NSFET shown in Fig.~\ref{fig_nsfet_device}. Each junction is treated as a single partition. The numbers in (b) denote the block indices. (c) Schematic matrix pattern resulting from the SuperMS partitioning, illustrating the connectivity among the 27 blocks in (b). The matrix pattern of the real-space Hamiltonian is essentially the same, as discussed in the text.
}
\end{figure}

\begin{figure}[tb]
\includegraphics[width=0.8\columnwidth]{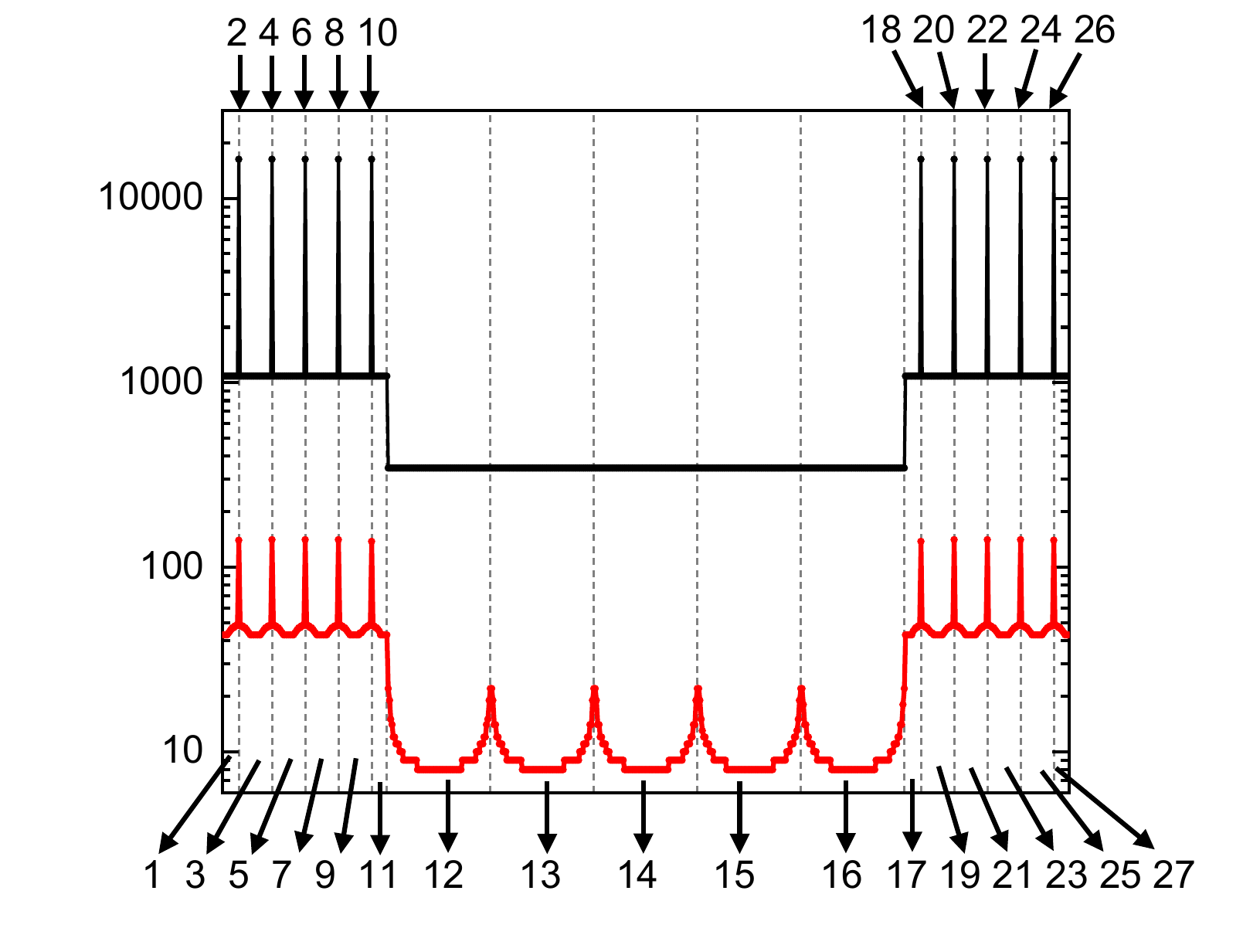}
\caption{\label{fig_nsfet_modes} Number of SuperMS modes (red) and the corresponding number of real-space grid points (black) in the various blocks of the five-stack NSFET shown in Figs.~\ref{fig_nsfet_device} and \ref{fig_nsfet_partition}. The numbers indicated by the arrows correspond to the block indices in Fig.~\ref{fig_nsfet_partition}(b).
}
\end{figure}

Figure~\ref{fig_nsfet_partition} illustrates the real-space discretization and SuperMS partitioning. In the actual simulations, mesh spacings of $0.25\,\mathrm{nm}$ along the $x$ and $z$ directions and 0.33 nm along the $y$ direction are employed, resulting in a total of $N=571{,}555$ real-space grid points. The resulting real-space Hamiltonian is thus a large sparse matrix of dimensions $N\times N$. For SuperMS, the device is partitioned as shown in Fig.~\ref{fig_nsfet_partition}(b), with a total of $P=663$ partitions. Note that each junction is treated as a single SuperMS partition (there are ten junctions in a five-stack NSFET), whereas the source/drain and bridge regions are partitioned into layers perpendicular to the respective directions of current flow, with the spacing between adjacent layers equal to the corresponding real-space grid spacing. Figure~\ref{fig_nsfet_partition}(c) shows the block pattern of the SuperMS Hamiltonian. The pattern of the real-space Hamiltonian is essentially the same, except that the real-space grid points within each junction block are grouped into a single partition in SuperMS. The Hamiltonian pattern with widely scattered non-zero elements attests to the difficulty of applying both the conventional MS and the standard RGF methods. SuperMS, however, can readily accommodate such a Hamiltonian structure, as it reduces the Hamiltonian dimension of each partition individually. Figure~\ref{fig_nsfet_modes} shows the Hamiltonian reduction achieved by SuperMS for Valley 2. The automatically generated modes in response to changes in geometry are clearly seen in the figure. For instance, the number of modes in the bridge labeled as block 12 in the figure increases toward the junctions located on both sides of the bridge, from 8 modes at the center up to 22 modes near the junctions, indicating that 14 additional modes are generated. For each junction, the reduction in Hamiltonian dimension achieved by SuperMS is huge, from $16{,}275$ in real space to approximately 140 in SuperMS.

\begin{figure}[tb]
\includegraphics[width=\columnwidth]{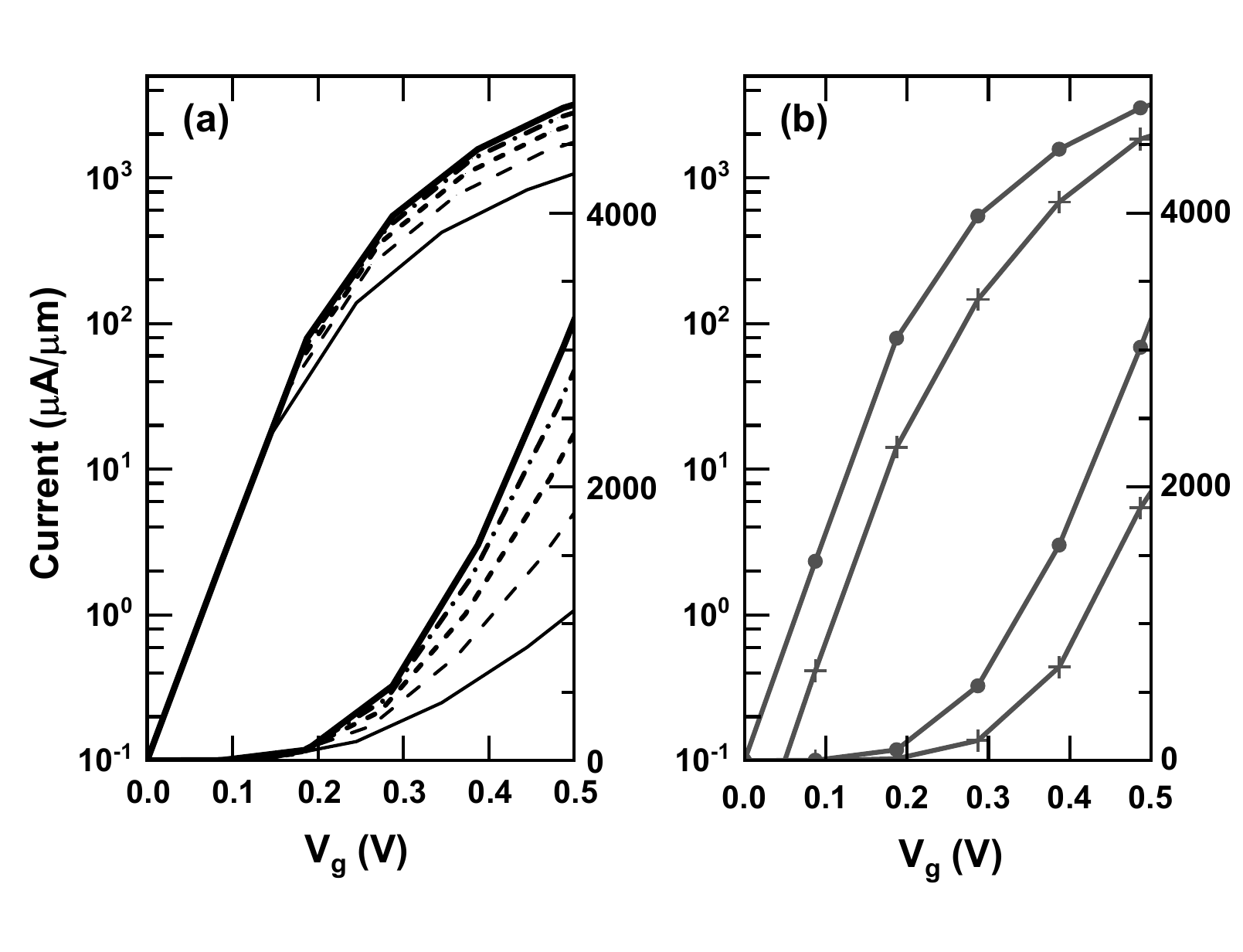}
\caption{\label{fig_nsfet_IV}(a) The current-voltage characteristics of NSFETs with the number of stacks $N_S$ varying from 1 to 5. Thin solid, dashed, short-dashed, dash-dotted, and thick solid lines correspond to $N_S$ = 1, 2, 3, 4, and 5, respectively. (b) Comparison of ballistic (crosses) and dissipative (circles) currents for the five-stack NSFET. In (a) and (b), the left and right axes use logarithmic and linear scales, respectively. The currents are normalized to the effective width of $2\times\text{(channel width + channel height)}$.}
\end{figure}

\begin{table}[tb]
\includegraphics[width=\columnwidth]{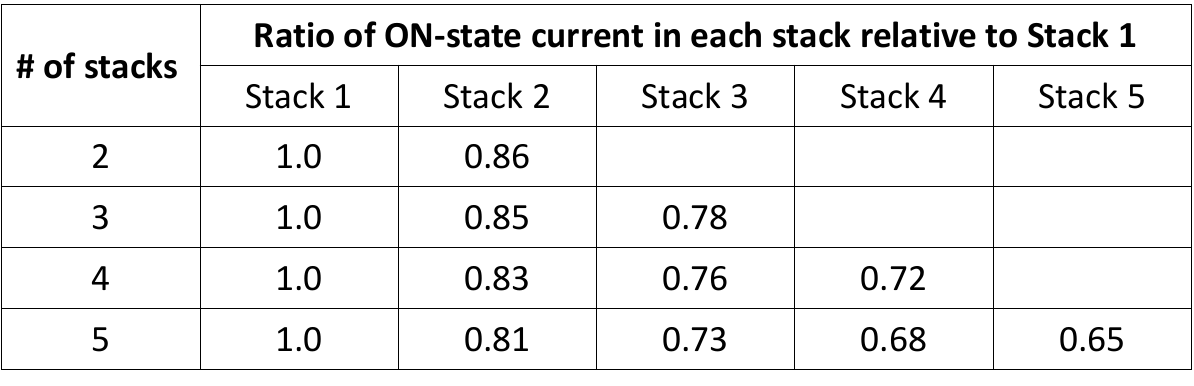}
\caption{\label{table_nsfet_Istack} Current in each nanosheet stack normalized to that in the topmost stack for NSFETs with different numbers of stacks.}
\end{table}

With the SuperMS Hamiltonian and the coupled RGF method, a self-consistent SCBA–NEGF–Poisson calculation for a single bias point takes $20 \sim 30$ minutes using 32 cores of an Intel Xeon 6526Y processor at 2.8 GHz, with convergence criteria of $1\,\mathrm{meV}$ for the Poisson solver and 0.1\% for the SCBA current calculation. The computational efficiency achieved by the combination of SuperMS and the coupled RGF scheme enables fully quantum mechanical simulations of realistically sized three-dimensional devices.

Figure~\ref{fig_nsfet_IV}(a) shows the current–voltage characteristics of NSFETs as the number of nanosheet stacks increases from 1 to 5. The individual nanosheet dimensions and other relevant device dimensions are the same as those shown in Fig.~\ref{fig_nsfet_device}. The source/drain doping concentration is $10^{20}$ cm$^{-3}$, and an abrupt doping profile is assumed at the boundaries of the gated channel region, which is assumed to be intrinsic. The applied drain voltage is $0.5\,\mathrm{V}$. The parameters for electron–phonon scattering, such as the deformation potentials and angular frequencies of acoustic and optical phonons, are taken from Ref.~\cite{Jacoboni1983}. As shown in Fig.~\ref{fig_nsfet_IV}(a), the ON-current saturates as the number of nanosheet stacks increases. Table \ref{table_nsfet_Istack} lists the current in each stack normalized to that in the topmost stack, revealing a gradual decrease in current from the topmost to the bottommost stack. Figure~\ref{fig_nsfet_IV}(b) shows that electron–phonon scattering enhances the current relative to the purely ballistic current by facilitating electron injection into the narrow nanosheet channels. This behavior is associated with the so-called quantum access resistance, which arises from electron backscattering during injection from the wide source region into the narrow channels of an NSFET~\cite{Laux2002,Venugopal2004,KimKyoungYeon2025}. In the top-contacted device shown in Fig.~\ref{fig_nsfet_device}, electron–phonon scattering also facilitates a change in the electron momentum direction from the $z$ direction to the $x$ direction~\cite{Kim2019}, resulting in the substantial difference between the ballistic and dissipative currents observed in Fig.~\ref{fig_nsfet_IV}(b).

The two examples considered in this Section demonstrate the applicability of SuperMS to realistic three-dimensional devices involving multiple terminals, complex geometries and current paths, for which conventional MS and direct real-space simulations are impractical. 

\section{\label{sec_conclusion}Conclusions}

SuperMS represents a fundamental departure from the conventional MS method. Whereas conventional MS proceeds from local modes of a periodic unit cell to a global device representation, SuperMS takes the opposite approach, deriving adaptive local bases from the global Bloch states of the entire device. This reversal in basis construction enables arbitrary partitioning of the simulation domain and the automatic generation of modes in response to spatial variations in geometry, potential, and physical environment. These intrinsic properties allow SuperMS to combine the accuracy and versatility of the real-space NEGF method with the computational efficiency of the MS method. In practice, this translates into orders-of-magnitude speedup, reducing simulation times from weeks or months to hours, with deviations from real-space results typically remaining within a few percent. In summary, SuperMS makes previously inaccessible large-scale quantum transport problems computationally tractable, thereby establishing a practical and scalable framework for fully quantum mechanical modeling of advanced semiconductor devices.

\begin{acknowledgments}
This work was supported by Samsung Research Funding and the Incubation Center of Samsung Electronics under Project No. SRFC-IT2402-14.
\end{acknowledgments}

\bibliography{superMS}% Produces the bibliography via BibTeX.

\newpage
\appendix

\section{\label{appendix}COUPLED RGF SCHEME}

For a top-contacted NSFET such as that shown in Fig.~\ref{fig_coupled_RGF}, we first calculate $G_{ii}^{0}$ and $G_{ii}^{n0}$ for the individual edge blocks $i$ ($i = 5,\ldots,12$) using the standard RGF method~\cite{Svizhenko2002}. For an edge block $i$,
$G_{ii}^{0} = \left( A_{ii} \right)^{-1}$, where $A_{ii} = E - H_{ii} - \Sigma_{ii}$ is the $(i,i)$ block of the matrix $\mathbf{A =}E\mathbf{I - H -}\mathbf{\Sigma}$. The block pattern of $\mathbf{A}$ is explicitly shown in Fig.~\ref{fig_coupled_RGF_A}(a). Having obtained $G_{ii}^{0}$, we express the retarded GFs of the node blocks as
\begin{eqnarray}
G_{Z^{'}Z^{'}} &=& \left( \mathscr{A}_{Z^{'}Z^{'}} \right)^{-1}, \\
\mathscr{A}_{Z^{'}Z^{'}} &=& A_{Z^{'}Z^{'}} - A_{Z^{'}Z}\left\lbrack A_{ZZ} \right\rbrack^{-1}A_{ZZ^{'}},
\end{eqnarray}
where $Z = \{5,\ldots,12\}$ and $Z^{'} = \{1,\ldots,4\}$ denote the sets of edge and node blocks, respectively, as indicated in Fig.~\ref{fig_coupled_RGF_A}. Note that $A_{ZZ}$ is block-diagonal, and the nonzero blocks of $A_{ZZ^{'}}$ and $A_{Z^{'}Z}$ correspond to the connections between the edge and node blocks. Figure~\ref{fig_coupled_RGF_A}(b) illustrates examples of the block elements of $\mathscr{A}_{Z^{'}Z^{'}}$.

Since $\mathscr{A}_{Z^{'}Z^{'}}$ can be arranged in block-tridiagonal form by grouping nodes (1, 2) and (3, 4) into pairs, as shown in Fig.~\ref{fig_coupled_RGF_ABS}, we can employ the RGF method to evaluate $G_{Z^{'}Z^{'}}$ and $G^n_{Z^{'}Z^{'}}$ as described below.

\subsection{Evaluation of node block Green's functions}

\begin{figure}[tb]
\includegraphics[width=\columnwidth]{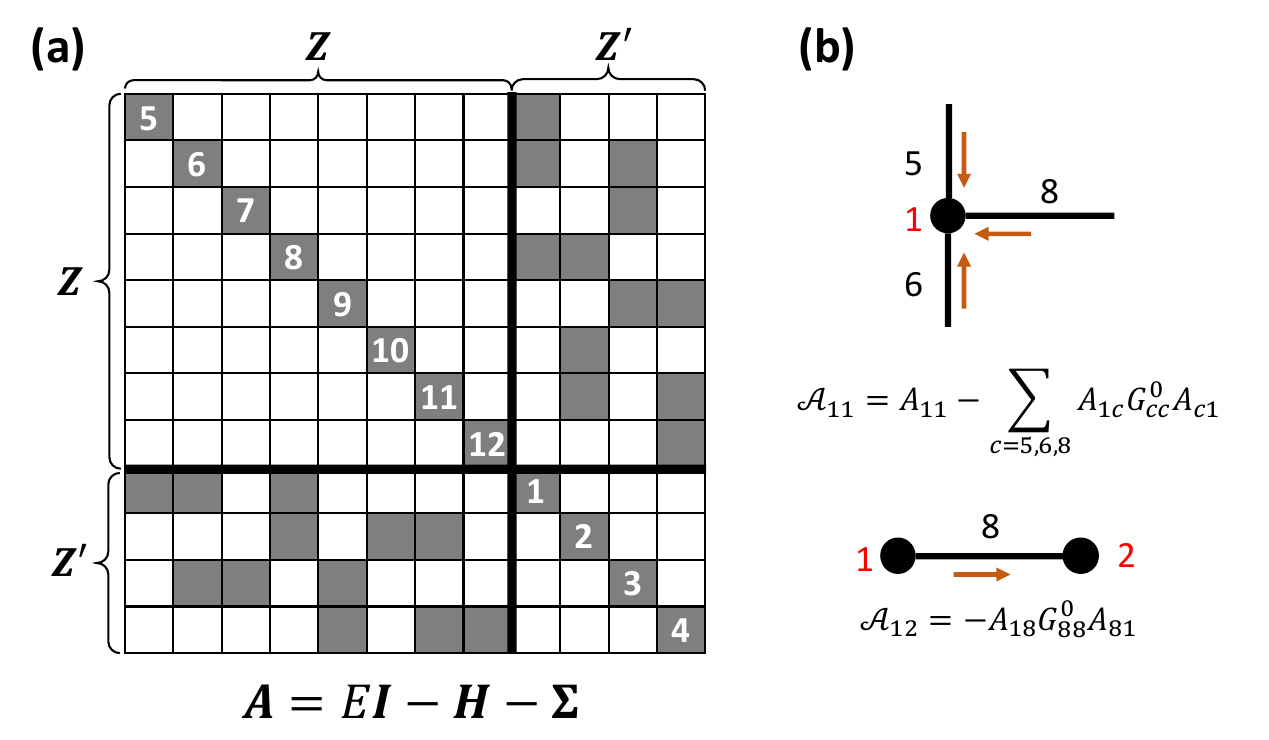}
\caption{\label{fig_coupled_RGF_A} 
(a) Block pattern of the matrix $\mathbf{A}$ for the structure shown in Fig.~\ref{fig_coupled_RGF}, with the edge and node blocks grouped separately for the coupled RGF scheme. Nonzero blocks are shaded. (b) Illustration of the construction of the effective node-matrix blocks $\mathscr{A}_{11}$ and $\mathscr{A}_{12}$.
}
\end{figure}

For the matrix $\mathbf{A}$ shown in Fig.~\ref{fig_coupled_RGF_A}(a), we use the relation
\begin{eqnarray}
\begin{pmatrix}
A_{ZZ} & A_{ZZ^{'}} \\
A_{Z^{'}Z} & A_{Z^{'}Z^{'}}
\end{pmatrix}\begin{pmatrix}
g_{ZZ}^{n} & g_{ZZ^{'}}^{n} \\
g_{Z^{'}Z}^{n} & g_{Z^{'}Z^{'}}^{n}
\end{pmatrix} \nonumber \\
= \begin{pmatrix}
\Sigma_{ZZ}^{in} & 0 \\
0 & \Sigma_{Z^{'}Z^{'}}^{in}
\end{pmatrix}
\begin{pmatrix}
g_{ZZ}^{a} & g_{ZZ^{'}}^{a} \\
g_{Z^{'}Z}^{a} & g_{Z^{'}Z^{'}}^{a}
\end{pmatrix},
\end{eqnarray}
where $g^{a} = \left( g^{L} \right)^{+}$, with $g^{L}$ denoting the left-connected GF. The electron correlation function $G_{Z^{'}Z^{'}}^{n}$ is then expressed as
\begin{equation}
G_{Z^{'}Z^{'}}^{n} = G_{Z^{'}Z^{'}}{\overline{\Sigma}}_{Z^{'}Z^{'}}^{in}G_{Z^{'}Z^{'}}^{+},
\label{eq_GnZpZp}
\end{equation}
where
\begin{eqnarray}
{\overline{\Sigma}}_{Z^{'}Z^{'}}^{in} &=& \Sigma_{Z^{'}Z^{'}}^{in} + A_{Z^{'}Z}g_{ZZ}^{n}A_{ZZ^{'}}^{+}, \\
g_{ZZ}^{n} &=& \left( A_{ZZ} \right)^{-1}\Sigma_{ZZ}^{in}\left( A_{ZZ}^{+} \right)^{-1},
\end{eqnarray}
and $A_{ZZ^{'}}^{+} \equiv \left( A^{+} \right)_{ZZ^{'}} = \left( A_{Z^{'}Z} \right)^{+}$.

\begin{figure}[tb]
\includegraphics[width=\columnwidth]{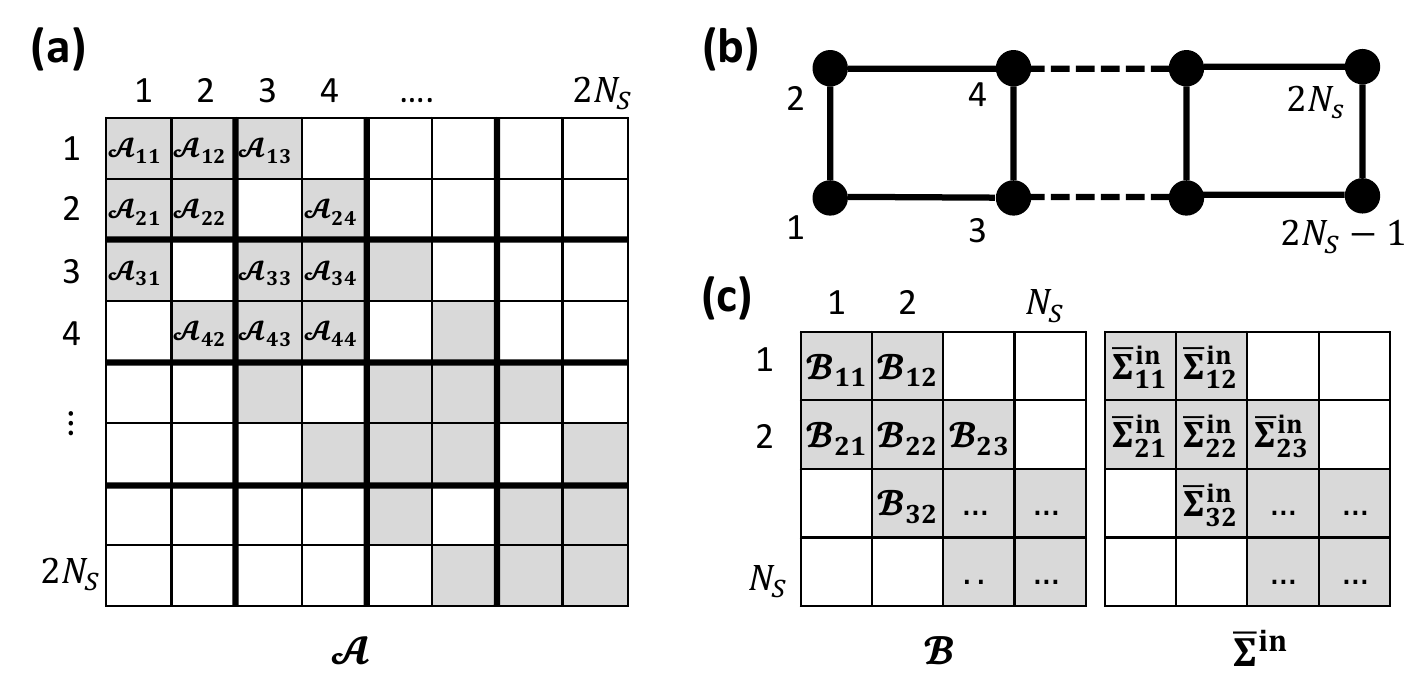}
\caption{\label{fig_coupled_RGF_ABS} 
(a) Block pattern of $\mathscr{A}$ corresponding to the node configuration shown in (b). (b) Node configuration of a multi-stack NSFET, with the numbers denoting the node indices defined in Fig.~\ref{fig_coupled_RGF}. (c) Block-tridiagonal patterns of $\mathscr{B}$ and the effective in-scattering self-energy $\overline{\Sigma}^{\mathrm{in}}$ obtained by grouping the nodes connected by each nanosheet bridge into pairs. Nonzero blocks are shaded.
}
\end{figure}

By grouping the node blocks connected by each nanosheet bridge into pairs, namely, (1, 2) and (3, 4) in the example of Fig.~\ref{fig_coupled_RGF}, we construct a block-tridiagonal matrix $\mathscr{B}$, as shown in Fig.~\ref{fig_coupled_RGF_ABS}. The effective in-scattering self-energy ${\overline{\Sigma}}^{in}$ also takes a block-tridiagonal form in this representation. The evaluation of the node GFs thus reduces to an RGF problem involving block-tridiagonal matrices $\mathscr{B}$ and ${\overline{\Sigma}}^{in}$. However, since the standard RGF method generally assumes a block-diagonal $\Sigma^{in}$, we extend the method to accommodate a block-tridiagonal $\Sigma^{in}$, as described in Sec.~\ref{sec_tridiagonal_SigmaIn}.

\subsection{Update of edge block Green's functions}

\begin{figure}[tb]
\includegraphics[width=\columnwidth]{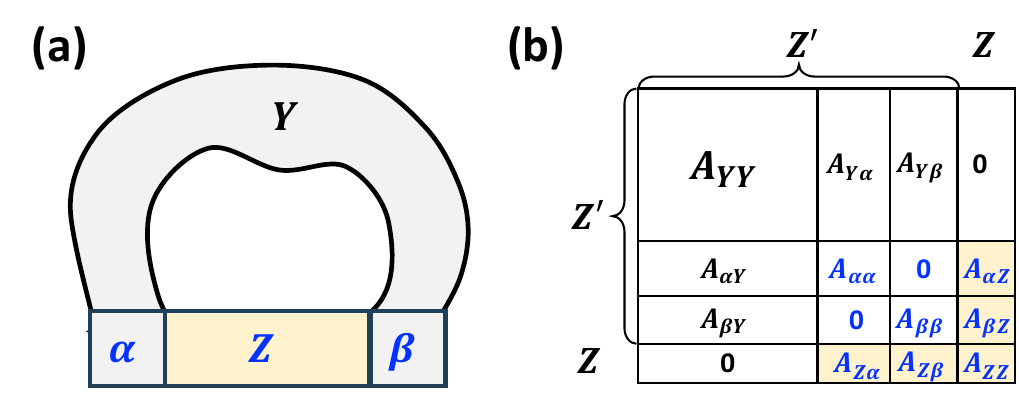}
\caption{\label{fig_coupled_RGF_revise} 
(a) Schematic illustration of the device configuration used to update the GFs of block $Z$, which is connected to blocks $\alpha$ and $\beta$. Region $Y$ denotes the remainder of the device. (b) Block pattern of the matrix $\mathbf{A}$ rearranged for updating the GFs of block $Z$.
}
\end{figure}

The node GFs obtained above are used to update the edge GFs. We consider the general configuration shown in Fig.~\ref{fig_coupled_RGF_revise}, where block $Z$, whose GFs are to be determined, is connected to blocks $\alpha$ and $\beta$. We define $Z^{'}=\{Y,\alpha,\beta\}$, where $Y$ denotes the remainder of the device.

For the retarded GF $G$, we start with the Dyson equation,
\begin{equation}
G_{ZZ} = G_{ZZ}^{0} + G_{ZZ}^{0}A_{ZZ^{'}}G_{Z^{'}Z^{'}}A_{Z^{'}Z}G_{ZZ}^{0}.
\end{equation}
Since block $Z$ is connected only to blocks $\alpha$ and $\beta$, the elements of the coupling matrix $A_{ZZ^{'}}$ connecting $Z$ to $Y$ are all zero. The above equation therefore reduces to
\begin{equation}
G_{ZZ} = G_{ZZ}^{0} + G_{ZZ}^{0}A_{Zc}G_{cc}A_{cZ}G_{ZZ}^{0},
\end{equation}
where $c = (\alpha,\beta)$, and summation over the connected blocks is implied. Specifically,
\begin{equation}
A_{Zc}G_{cc}A_{cZ} = \sum_{p,q\in c}A_{Zp}G_{pq}A_{qZ}.
\end{equation}
As an example, the retarded GF of edge block 8 in Fig.~\ref{fig_coupled_RGF} is updated as
\begin{eqnarray}
G_{88} =\,&G_{88}^{0}&\,+\,G_{88}^{0}\left( A_{81}G_{11}A_{18} + A_{82}G_{22}A_{28}\right. \nonumber\\
&+&\left.A_{81}G_{12}A_{28} + A_{82}G_{21}A_{18}\right) G_{88}^{0}.
\label{eq_summation_convention}
\end{eqnarray}

For the electron correlation function $G^{n}$, we make use of the corresponding Dyson equation,
\begin{equation}
G^{n} = G^{n0} + G^{n0}V^{+}G^{+} + G^{0}VG^{n},
\end{equation}
where
\begin{eqnarray}
\nonumber
&&G^{n} = \begin{pmatrix}
G_{Z^{'}Z^{'}}^{n} & G_{Z^{'}Z}^{n} \\
G_{ZZ^{'}}^{n} & G_{ZZ}^{n}
\end{pmatrix},\\
\nonumber
&&V = \begin{pmatrix}
0 & - A_{Z^{'}Z} \\
- A_{ZZ^{'}} & 0
\end{pmatrix}, \\
\nonumber
&&G^{0} = \begin{pmatrix}
G_{Z^{'}Z^{'}}^{0} & 0 \\
0 & G_{ZZ}^{0}
\end{pmatrix},\\
\nonumber
&&G^{n0} = \begin{pmatrix}
G_{Z^{'}Z^{'}}^{n0} & 0 \\
0 & G_{ZZ}^{n0}
\end{pmatrix}.
\end{eqnarray}
Substituting these expressions into the Dyson equation, we obtain
\begin{eqnarray}
\begin{aligned}
G_{ZZ}^{n}
={}& G_{ZZ}^{n0} + G_{ZZ}^{0}\left(-A_{ZZ^{'}}\right)G_{Z^{'}Z}^{n}
+ G_{ZZ}^{n0}\left(-A_{ZZ^{'}}^{+}\right)G_{Z^{'}Z}^{+} \\
={}& G_{ZZ}^{n0}
+ G_{ZZ}^{0}\left(A_{Zc}G_{cc}A_{cZ}\right)G_{ZZ}^{n0} \\
&+ G_{ZZ}^{0}\left(A_{Zc}G_{cc}^{n}A_{cZ}^{+}\right)G_{ZZ}^{0^{+}} \\
&+ G_{ZZ}^{n0}\left(A_{Zc}^{+}G_{cc}^{+}A_{cZ}^{+}\right)G_{ZZ}^{0^{+}},
\end{aligned}
\end{eqnarray}
where the repeated index $c$ implies summation over blocks $\alpha$ and $\beta$, as illustrated in Eq.~(\ref{eq_summation_convention}).

\subsection{\label{sec_tridiagonal_SigmaIn}
Extension of the RGF method to block-tridiagonal $\mathbf{\Sigma}^{\mathbf{in}}$}

In the standard RGF method for evaluating $G^{n}$, $\Sigma^{in}$ is generally assumed to be block-diagonal. Since the coupled RGF scheme involves a block-tridiagonal $\Sigma^{in}$, we extend the standard RGF method to accommodate this matrix structure.

Using the relation
\begin{eqnarray}
\nonumber
&&\begin{pmatrix}
A_{ZZ} & A_{ZZ^{'}} \\
A_{Z^{'}Z} & A_{Z^{'}Z^{'}}
\end{pmatrix}\begin{pmatrix}
g_{ZZ}^{n} & g_{ZZ^{'}}^{n} \\
g_{Z^{'}Z}^{n} & g_{Z^{'}Z^{'}}^{n}
\end{pmatrix} \\ 
&&= \begin{pmatrix}
\Sigma_{ZZ}^{in} & \Sigma_{ZZ^{'}}^{in} \\
\Sigma_{Z^{'}Z}^{in} & \Sigma_{Z^{'}Z^{'}}^{in}
\end{pmatrix}\begin{pmatrix}
g_{ZZ}^{+} & g_{ZZ^{'}}^{+} \\
g_{Z^{'}Z}^{+} & g_{Z^{'}Z^{'}}^{+}
\end{pmatrix},
\end{eqnarray}
we obtain the left-connected electron correlation function
\begin{eqnarray}
\nonumber
g_i^{nL} = g_i^{L}\Big(&&\Sigma_i^{in}
+ A_{i,i-1}g_{i-1}^{nL}A^{+}_{i-1,i}
- A_{i,i-1}g_{i-1}^{L}\Sigma_{i-1,i}^{in} \\
&&- \Sigma_{i,i-1}^{in}g_{i-1}^{L+}A_{i-1,i}^{+}\Big)g_i^{L+},
\end{eqnarray}
and similarly for the right-connected electron correlation function $g^{nR}$. The diagonal and nearest-neighbor off-diagonal blocks of $G^{n}$ are then obtained as
\begin{eqnarray}
G_{ii}^{n} &=& g_{i}^{nL} - g_{i}^{nL}A_{i,i + 1}^{+}G_{i + 1,i}^{+}  \nonumber \\
&& - g_{i}^{L}A_{i,i + 1}G_{i + 1,i}^{n} - g_{i}^{L} \Sigma_{i,i + 1}^{in}g_{i + 1}^{R+}A_{i + 1,i}^{+}G_{ii}^{+} \nonumber \\
G_{i + 1,i}^{n} &=& - G_{i + 1,i + 1}A_{i + 1,i}g_{i}^{nL} - G_{i + 1,i + 1}^{n}A_{i + 1,i}^{+}g_{i}^{L +} \nonumber \\
&&+ g_{i + 1}^{R}\Sigma_{i + 1,i}^{in}g_{i}^{L +} - G_{i + 1,i}A_{i,i + 1}g_{i + 1}^{R}\Sigma_{i + 1,i}^{in} g_{i}^{L +}. \nonumber \\
\end{eqnarray}

\subsection{Off-diagonal blocks of Green's functions}

In the coupled RGF scheme, we also need to evaluate the off-diagonal GF blocks in the first and last block columns. These can be calculated recursively, starting from the corresponding diagonal blocks:
\begin{eqnarray}
G_{k1} &=& - g_{k}^{R}A_{k,k - 1}G_{k - 1,1}, \qquad (k > 1) \nonumber \\
G_{kN} &=& - g_{k}^{L}A_{k,k + 1}G_{k + 1,N}. \qquad (k < N).
\end{eqnarray}

Similarly, the off-diagonal GF blocks in the first and last block rows are given by
\begin{eqnarray}
G_{1k} &=& - G_{1,k - 1}A_{k - 1,k}g_{k}^{R}, \qquad (k > 1) \nonumber \\
G_{Nk} &=& - G_{N,k + 1}A_{k + 1,k}g_{k}^{L}. \qquad (k < N).
\end{eqnarray}

For the electron correlation function $G^{n}$, the off-diagonal blocks in the first and last block columns are expressed as
\begin{eqnarray}
    G^{n}_{k1} =&-&g^{R}_{k} A_{k,k-1} G^{n}_{k-1,1}-g^{nR}_{k} A^{+}_{k,k-1} G^{+}_{k-1,1} \nonumber\\
    &+&g^{R}_{k} \Sigma^{in}_{k,k-1} G^{+}_{k-1,1},\qquad (k>1) \nonumber\\
    G^{n}_{kN} = &-&g^{L}_{k} A_{k,k+1} G^{n}_{k+1,N}-g^{nL}_{k} A^{+}_{k,k+1} G^{+}_{k+1,N} \nonumber\\ 
    &+&g^{L}_{k} \Sigma^{in}_{k,k+1} G^{+}_{k+1,N}.\qquad (k<N)
\end{eqnarray}
Finally, the corresponding GF blocks in the first and last block rows are obtained from the Hermiticity of $G^{n}$ as $G_{1k}^{n} = \left( G_{k1}^{n} \right)^{+}$ and $G_{Nk}^{n} = \left( G_{kN}^{n} \right)^{+}$, respectively.

\end{document}